\documentclass[aoas]{imsart}

\RequirePackage{amsthm,amsmath,amsfonts,amssymb}
\RequirePackage[authoryear]{natbib}
\RequirePackage[colorlinks,citecolor=blue,urlcolor=blue]{hyperref}
\RequirePackage{graphicx}
\RequirePackage{booktabs}
\RequirePackage{array}
\RequirePackage{tabularx}
\RequirePackage{xcolor}
\RequirePackage{soul}

\startlocaldefs
\makeatletter\def\journal@name{}\def\journal@url{}\makeatother
\numberwithin{equation}{section}
\theoremstyle{definition}

\sethlcolor{yellow}

\newcommand{\gene}[1]{\textit{#1}}
\newcommand{\logit}{\operatorname{logit}}
\newcommand{\pr}{\operatorname{Pr}}
\newcommand{\E}{\operatorname{E}}
\newcommand{\B}{\mathrm{B}}
\newcommand{\G}{\Gamma}
\newcommand{\bx}{\mathbf{x}}
\newcommand{\bgamma}{\boldsymbol{\gamma}}
\newcommand{\bu}{\mathbf{u}}
\newcommand{\GI}{\ensuremath{\mathrm{G1}}}
\newcommand{\GII}{\ensuremath{\mathrm{G2}}}
\newcommand{\GIII}{\ensuremath{\mathrm{G3}}}
\newcommand{\GIVa}{\ensuremath{\mathrm{G4a}}}
\newcommand{\GIVb}{\ensuremath{\mathrm{G4b}}}
\newcommand{\GXII}{\ensuremath{\mathrm{G12}}}
\newlength{\simarmw}
\endlocaldefs

\begin{document}

\begin{frontmatter}
\title{Gene-level burden of hypomorphic variation in rare-disease cohorts with external controls: a Bayesian hurdle model with calibrated within-cohort evidence}
\runtitle{Hurdle model with within-cohort evidence}

\begin{aug}
\author[1,2]{\fnms{Paolo}~\snm{Dalena}\thanksref{t1}\orcid{0000-0003-2920-9572}}
\author[3]{\fnms{Alberto}~\snm{Caimo}\orcid{0000-0001-8956-7166}}
\author[2]{\fnms{Anna Monica}~\snm{Bianco}\orcid{0000-0001-8101-9659}}
\author[2]{\fnms{Ronald}~\snm{Rodrigues de Moura}\orcid{0000-0002-9112-7167}}
\author[4]{\fnms{Giulia}~\snm{Barbati}\orcid{0000-0001-8942-5686}}
\author[2,4]{\fnms{Adamo Pio}~\snm{d'Adamo}\orcid{0000-0001-9367-4909}}
\address[1]{Department of Mathematics, Informatics and Geosciences, University of Trieste, Trieste, Italy}
\address[2]{Institute for Maternal and Child Health IRCCS Burlo Garofolo, Trieste, Italy}
\address[3]{School of Mathematics and Statistics, University College Dublin, Dublin, Ireland}
\address[4]{Clinical Department of Medical, Surgical and Health Sciences, University of Trieste, Trieste, Italy}
\thankstext{t1}{Corresponding author: \href{mailto:paolo.dalena@burlo.trieste.it}{paolo.dalena@burlo.trieste.it}.}
\end{aug}

\begin{abstract}
Gene-level burden analyses of rare diseases often compare a few dozen probands with public
controls. Some differences between the cohort and the controls, such as population structure among rare variants,
survive technical safeguards, and a label permutation cannot calibrate the case--control signals they produce. We
propose a Bayesian hurdle model for per-individual, per-gene scores of predicted hypomorphic variation, with one
part for carrier status and one for the score among carriers. Each part has a common gene field, structured by a
gene network or unstructured, and gene-specific deviations for every study group, so that probands, unaffected
parents and controls are described jointly and the contribution of the network is estimated part by part.
The parents share the cohort difference and reveal it when
compared with the controls. We therefore require a second level of evidence from within the cohort (probands
against parents, transmissions in families, candidate de novo events) and calibrate the two-level rule by
redrawing the transmissions in the real families and refitting the model. In a semi-synthetic simulation the rule
retained inherited and de novo signals and removed most cohort-level ones, but not technical artefacts that mimic
de novo events; at equal list size it performed like a rule built from standard tests. In paediatric cholestasis
(49 probands, 40 parents, 103 population controls), the unaffected parents exceeded the controls in total
hypomorphic burden as much as the probands did, an excess confined to variants absent from gnomAD, to which the
public controls contributed. One gene, \gene{ATP7B}, met both levels through the score among carriers, which a test of carrier status does not
detect (8 transmissions, none untransmitted; $p=0.010$ conditional on the selection; 0.33 genes expected by chance);
it was at the level-1 threshold without the genes of the clinical reports.
\end{abstract}


\end{frontmatter}

\section{Introduction}\label{sec:intro}

Exome and genome sequencing have made gene-level analyses of rare variation the standard approach to
the genetics of rare diseases. Burden tests aggregate the variants observed in a gene into a single
quantity per individual and compare its distribution between cases and controls; variance-component
tests such as SKAT relax the assumption that all aggregated variants act in the same direction
\citep{wu2011skat,lee2014rare}. Rare-disease cohorts seldom exceed a few dozen probands, which limits the power of
any gene-wise analysis, and sequencing population controls for each study is rarely possible; public resources
such as the 1000 Genomes Project are a natural substitute \citep{genomes2015,byrskabishop2022}. This paper addresses the comparison of a recruited cohort with such external
controls.

Differences in capture, coverage and variant calling between the cases and the public controls change the
probability that a variant is detected. These technical differences can produce gene-level burden differences that
have nothing to do with disease \citep{guo2018trapd,hendricks2018proxecat}. Both cited approaches compare functional
variation with synonymous variation, which is assumed to be unrelated to disease but equally exposed to technical
artefacts. We adopt the same logic in the form of a negative-control outcome \citep{lipsitch2010}. CoCoRV
\citep{chen2022cocorv,tithi2026cocorvnf} applies the same quality control and filtering to the cases and to public
controls, tests burden within ancestry strata and estimates the residual inflation; its latest version uses the
gnomAD and All of Us data as controls. These methods work with summary counts of the controls. In our setting the
genotypes of the controls are available individually, and the parents of the probands provide a second level of
evidence within the cohort. In addition, we
call the variants of the public controls from their sequence reads with the protocol of the cases, repeat the
analysis on the positions callable in every series, and label candidates whose control carrier counts change between
two call sets of the same control individuals.

Technical safeguards do not address differences between the recruited cohort and the external controls that
are not technical, such as population structure among rare variants that common variants do not reveal
\citep{mathieson2012}, nor technical effects shared by every sample processed in-house that the safeguards do not
capture. A label permutation exchanges cases and controls and therefore cannot calibrate against a cohort
difference of either kind. The unaffected parents of the probands share the cohort difference and reveal it
when they are compared with the same controls. They also provide two sources of evidence that do not depend on the
external controls: the comparison of probands with parents within the cohort, and the transmission of variants from
heterozygous parents to affected children, which is immune to population structure
\citep{spielman1993tdt,he2014rvtdt}. We combine the case--control evidence with this within-cohort evidence in a
two-level rule. Since the probands who carry the transmitted alleles also contribute to the case--control
selection, the two levels are not independent. We therefore calibrate the rule by redrawing the transmissions in the
real families and repeating the whole analysis, a form of gene dropping \citep{maccluer1986genedropping}.

Such a rule needs all study groups on a common scale: probands with and without a molecular diagnosis, parents and
controls, compared in several contrasts within one analysis that can be repeated on every redrawn data set. We
obtain this scale from a single hierarchical model. The variation relevant to many recessive and oligogenic disorders (in which variants in a few genes act jointly) is not limited to
protein-truncating variants. Variants that reduce protein function without abolishing it, hypomorphic in the
strict sense, include many missense and splice variants, whose effect can now be weighted by predictors such as
AlphaMissense and SpliceAI \citep{cheng2023alphamissense,jaganathan2019spliceai}. For each individual and each gene of a
disease-specific network we compute a score that sums the predicted weights of the variants carried, from partial
reductions of function to its complete loss; we call the score hypomorphic in this broader sense.
Such scores are semi-continuous: most individuals carry no weighted variant in a given gene, whereas the positive
values vary over a continuous range. We model them with a hurdle likelihood \citep{mullahy1986}, with a Bernoulli
part for carrying any weighted variant and a Gamma part for the score among carriers, which separates carrier
frequency from the effect of the variants carried. Each part has a common gene field, which describes the baseline
burden of each gene, and independent gene-specific deviations for each study group. The contrast between the
deviations of two groups measures, gene by gene, the departure from the group-wide difference, and every contrast
of every part receives a posterior probability from the same fit.

The genes responsible for clinically similar disorders tend to encode proteins that interact or take part in the
same pathways. Network-based methods exploit this by propagating evidence from known disease genes to their
neighbours in molecular interaction networks \citep{cowen2017}. They are usually applied in a second step, to the
gene-level statistics of a separate association analysis, such as $p$-values; the uncertainty of the gene-level
estimates is therefore not carried into the network analysis. In our model the network enters through the common
field, which can carry an intrinsic conditional autoregressive (ICAR) prior on the network graph, in the tradition
of disease mapping \citep{besag1991,riebler2016}. The prior expresses the assumption that genes adjacent in the
network have a similar baseline burden. The network is thus part of the model rather than a post-processing step:
its uncertainty is propagated jointly with that of the gene-level estimates, genes with few carriers can borrow
strength from their neighbours, and the contribution of the network becomes a quantity that the data can estimate
rather than an assumption. Carrier status and the score among carriers need not depend on the network in the same
way, so the share of the field that follows the network is estimated separately for each part. The model is a latent Gaussian model, fitted with integrated nested Laplace approximations
\citep{rue2009inla}.

We assess the two-level rule in a semi-synthetic simulation that adds signals of known form to the real data, and
we compare the model throughout with standard gene-wise tests. The simulation shows what the rule can and cannot
do: it retains inherited and de novo signals (from variants present in a child but in neither parent) and removes most cohort-level ones, but its de novo route also admits
technical artefacts, so that de novo events in candidate genes require independent confirmation. At equal list
size the model and standard tests have similar power, the model being more sensitive to inherited signals and the
Fisher test of carrier status to de novo ones. What the model contributes is the joint description of all groups on
which the calibrated rule rests, the separation of carrier frequency from the effect of the variants carried, and
an estimate, part by part, of the contribution of the network.

We present the method with an application to paediatric cholestasis, a group of disorders of bile formation
and secretion with marked genetic heterogeneity: at least thirteen forms of progressive familial intrahepatic
cholestasis alone, each caused by variants in a different gene, have been described \citep{vitale2025pfic}, and
the list keeps growing \citep{bull2018pfic,hassan2022pfic}.
The cohort comprises probands with and without a molecular diagnosis and parents of probands, compared with
population controls whose variants were called from public high-coverage genomes. Its network contains 621 genes
obtained from curated cholestasis genes, their protein interactors and hepatic expression.

Section~\ref{sec:data} describes the data, the scores and the network. Section~\ref{sec:model}
presents the model and Section~\ref{sec:inference} the inferential procedures, including the two-level rule.
Section~\ref{sec:simulation} reports the semi-synthetic simulation, Section~\ref{sec:application} the
application and Section~\ref{sec:discussion} discusses the findings, limitations and extensions. The supplementary
material contains the details of score construction, network construction,
variant calling and its quality control, genetic identity and ancestry checks, computation, model checking, the comparison with
standard tests, the transmission-randomisation null with the conditional test of \gene{ATP7B}, and the comparison
with a Tweedie likelihood.

\section{Data}\label{sec:data}

\subsection{Study design}\label{sec:design}

The study includes five groups of individuals.
\begin{itemize}
\item[\GI:] 25 probands with paediatric cholestasis and a molecular diagnosis, that is, at least one variant
  reported as causal in their clinical report. The strength of the evidence behind the reported variants
  varies between probands. For a sensitivity analysis, a clinical geneticist reviewed the reported variants of
  every \GI\ proband under the criteria of \citet{richards2015acmg} and classified each diagnosis as solid,
  plausible or weak; the strict definition of \GI\ retains the 15 probands with a solid (8) or plausible (7)
  diagnosis. The broader definition is primary since it follows the clinical classification of the cohort and
  preserves the size of the group.
\item[\GII:] 24 probands with paediatric cholestasis and no molecular diagnosis.
\item[\GIII:] 40 parents of probands, forming 20 families with both parents sequenced and 21 affected children
  (one family has two affected siblings).
\item[\GIVa:] 103 population controls of Tuscan ancestry (TSI) from the 1000 Genomes Project
  \citep{genomes2015}, whose variants were called from public high-coverage genomes with the protocol of the cases
  (Section~\ref{sec:calling}).
\item[\GIVb:] 58 clinically healthy men, controls of an in-house cardiology cohort, sequenced and called with DRAGEN
  \citep{behera2025dragen}, used only to check the sign of case--control contrasts.
\end{itemize}
A pooled proband group \GXII\ (\GI\ and \GII, 49 probands) is used in the contrasts of all probands
with controls and with parents. Family relations were verified genetically (Section~\ref{sec:qc}). Probands were
assigned to \GI\ or \GII\ according to the molecular diagnoses available in 2025, when the groups were defined.
Diagnoses obtained later did not change the assignment and are discussed with the clinical review of the results
(Section~\ref{sec:review}).

Probands and parents were enrolled between February 2018 and December 2025 in a multicentre study of the
phenotypic and genotypic characterisation of inherited cholestasis, coordinated by the Institute for Maternal
and Child Health IRCCS Burlo Garofolo, Trieste, Italy (project RC 26/17). Enrolment was both
retrospective and prospective. Probands were referred by the gastroenterology and hepatology units of 18
Italian centres: ISMETT, Palermo; IRCCS Burlo Garofolo and Ospedale di Cattinara, Trieste; Ospedale Sant'Anna,
Cona (Ferrara); AOU Meyer, Florence; the University of Padua, Padua; AOU Pisana, Pisa; Ospedale Pediatrico Bambino Ges\`u
and Policlinico Umberto I, Rome; AOU San Giovanni di Dio e Ruggi d'Aragona, Salerno; Ospedale di Baggiovara,
Modena; the Clinica Gastroenterologica, Genova Levante; the Medicina 1 unit, Novara; and centres in Turin, Naples,
Milan, Ostuni and Udine. Inclusion required onset
before 18 years of age and at least one of the following: direct bilirubin above 1.5 mg/dL,
$\gamma$-glutamyl transferase above 200 U/L, serum bile acids above 50 $\mu$mol/L, or histological evidence
of biliary disease on liver biopsy. Before sequencing, the referring hepatologists excluded major anomalies of
the extrahepatic bile ducts and of the biliopancreatic junction, such as biliary atresia and choledochal cyst,
and other causes of liver disease, including infectious, metabolic, anatomical and environmental causes.
Probands enrolled retrospectively were also required to have no known causal variant in \gene{ATP8B1},
\gene{ABCB11} or \gene{ABCB4}, the genes of the three classical forms of progressive familial intrahepatic
cholestasis. The protocol provided for blood samples from both parents of each proband.

The \GIVb\ controls were enrolled between January 2022 and December 2025 at the cardiology clinic of Ospedale di
Cattinara, Trieste, and their samples were sent to IRCCS Burlo Garofolo for diagnostic genetic testing.

The study protocol was approved by the Regional Ethics Committee of Friuli Venezia Giulia (Comitato Etico Unico
Regionale, CEUR FVG); the study was conducted in accordance with the
Declaration of Helsinki. Written informed consent was obtained from the parents or legal guardians of minors and
from adult participants. The consent covers the genetic analysis, from a gene panel to the whole exome, the
storage of samples and coded data, their use for research and the publication of results, including findings
in single participants, without information that identifies them. The study in which the \GIVb\ controls were enrolled was approved by the competent ethics committee. Their
informed consent covers the use of their genetic data for research, including their use as controls in other
studies, and the publication of results in aggregate form.

The comparisons of interest are of two kinds. The case--control contrasts compare probands with the external
controls. The primary ones are \GIVa\ against \GI, since \GI\ contains the individuals in whom variants of
cholestasis genes are known to be present, and \GIVa\ against \GXII, which uses all the probands. The within-cohort contrasts compare probands with
parents (\GIII\ against \GI, \GII\ or \GXII) and \GII\ with \GI; they are internal to the in-house data and are
not exposed to the differences between in-house and public data. The comparison of parents with external
controls is used as a negative control (Section~\ref{sec:twolevel}).

\subsection{Sequencing and harmonised variant calling}\label{sec:calling}

\paragraph{In-house exomes} Probands and parents underwent exome sequencing in two runs, in 2023 (52 exomes,
sequenced by Macrogen) and 2025 (50 exomes, sequenced by AB Analitica), each with the capture design of its
provider and paired-end reads of $2\times 150$ bp. Thirteen probands were sequenced in both runs; their 2023 call
set is used, whereas the 2025 call set serves as a technical replicate. Parents come mostly from the 2025 run (30 of
40) and probands mostly from 2023 (42 of 49). Reads were aligned to GRCh38 with BWA-MEM and base qualities were
recalibrated with GATK. The alignments were produced in processing batches with minor version differences: in the
2023 run, 30 exomes were aligned with BWA-MEM 0.7.18 and recalibrated with GATK 4.5.0.0, 4 with BWA-MEM 0.7.19 and
GATK 4.5.0.0, and 18 with BWA-MEM 0.7.19 and GATK 4.6.2.0; the 50 exomes of the 2025 run with BWA-MEM 0.7.19 and GATK
4.6.2.0. Germline variants of all in-house exomes were called in a single run of Strelka2 version 2.9.10
\citep{kim2018strelka2} in exome mode. In this mode Strelka2 replaces the empirical variant scoring model used for
genomes with fixed thresholds on quantities such as genotype quality and depth; its filters on excessive depth,
designed for genomes, are not applied. Only single-nucleotide variants that passed all the filters of the
caller were retained.

\paragraph{Public controls} The variants of the 1000 Genomes TSI individuals were called from the alignments of the
high-coverage (30$\times$) whole-genome release of the New York Genome Center (NYGC) \citep{byrskabishop2022},
which includes 103 of the 104 TSI individuals of the phase 3 exome series described below. The public variant calls
of that release, produced with a different caller and joint genotyping \citep{byrskabishop2022}, were not used:
calling the controls with the protocol of the cases removes the differences in detection that are due to the
caller. For each individual, the reads overlapping the exons of all protein-coding transcripts (Ensembl release 113)
of the 621 network genes, padded by 100 base pairs and merged (4.27 megabases in total), were retrieved from the
public CRAM files. They were called with Strelka2 version 2.9.10 in exome mode, restricted to the same intervals and
with the same filters as the in-house exomes. This reproduces the calling protocol of the cases on reads from a
different sequencing technology. Compared with the public calls of the same release in the exon intervals of three
chromosomes of one individual, our calls had a sensitivity of 98.8\% and a precision of 99.7\%
(Section~\ref{supp:recalling} of the Supplement).

\paragraph{Phase 3 exomes} The exome sequences of the same 104 TSI individuals from phase 3 of the 1000 Genomes
Project were processed with the in-house workflow. As exomes, they are closer to the cases in sequencing
technology than the NYGC genomes. This series would have been the primary control group if, on the exons of the 621
genes, its median sensitivity relative to the NYGC calls of the same individuals had reached 0.95 and its median
synonymous count had been within 5\% of the in-house median. Its median sensitivity was 0.52 and its synonymous count
11\% lower, consistent with the low and uneven coverage of the phase 3 exomes, so the NYGC calls are the control
group of every analysis. The phase 3 series is used only to label candidates whose control carrier counts depend on
the call set (Section~\ref{sec:labels}).

\paragraph{Cardiology controls} The \GIVb\ controls were sequenced at IRCCS Burlo Garofolo with the Twist Exome 2.0
capture and the Comprehensive Exome Spike-in (Twist Bioscience). Their variants were called against GRCh38 with
DRAGEN version 4.4 \citep{behera2025dragen}. The call sets supplied by the laboratory had been filtered
further: calls with an allele fraction below 5\%, calls flagged as mosaic and variants in a list of pseudogene
regions had been removed. These steps were not applied to the in-house exomes or to the public controls, another
reason why \GIVb\ serves only as a secondary control series.

\subsection{Quality control}\label{sec:qc}

\paragraph{Validation} The median ratio of heterozygous to homozygous-alternative calls on the exons of the network
genes, which falls outside its expected range when heterozygous calls are lost or spuriously added, was 1.73 in the
2023 run, 1.59 in the 2025 run, 1.73 in the phase 3 exomes and 1.62 in the NYGC calls, all within the acceptance
range of 1.3 to 2.0. The calls of the 2023 exomes included a median 99.65\% of the variants of a separate
processing of the same exomes.

\paragraph{Run effect} In the 13 probands sequenced twice, the median concordance of the 2025 call set with the
2023 one was 0.877, below the threshold of 0.98 required to pool the two runs without adjustment. The 2025 run
therefore enters every model as a fixed effect and a gene-specific deviation (Section~\ref{sec:likelihood}).

\paragraph{Identity} KING-robust kinship coefficients \citep{manichaikul2010king}, computed on the sites captured in
both runs, confirmed every recorded duplicate, parent--offspring, sibling and spouse relation and revealed no
unexpected relative. Sites captured in one run only were excluded, since they bias the coefficients downwards
and confound them with the run.

\paragraph{Ancestry} Hudson's $F_{\mathrm{ST}}$ \citep{bhatia2013fst} was computed on 11,353 common autosomal
variants that are also genotyped in the European populations of the 1000 Genomes high-coverage panel. Between the
in-house founders (the in-house individuals whose parents are not sequenced) and the TSI controls of the phase 3 exome series, processed like the cases, it was 0.00055
(jackknife standard error 0.00012). The technical floor, the $F_{\mathrm{ST}}$ between two processings of the same
individuals estimated on random halves of them, was 0.00035, so the excess was 1.7 standard errors, below the
threshold of 3; with the panel genotypes of the same TSI individuals, $F_{\mathrm{ST}}$ was 0.00088 (standard error
0.00022), an excess of 2.4. For comparison, $F_{\mathrm{ST}}$ between the in-house founders and the Iberian (IBS) and
Utah European (CEU) samples was 0.0025 and 0.0047. The difference between the cohort and the controls at common
variants therefore stayed below the pre-specified threshold, but excesses of 1.7 and 2.4 standard errors do not
exclude a small one: the probands come from centres across Italy, the controls from Tuscany alone. In a principal
component analysis fitted on the CEU, IBS, British (GBR) and Finnish (FIN) samples of the panel, on which the TSI controls and the in-house individuals were projected, seven of the 68 in-house founders lay outside the
range of the TSI controls, all but one towards the northern European samples: six probands without sequenced parents
and one parent. Section~\ref{sec:sensitivity} repeats the analysis without these seven individuals. Section~\ref{supp:identity} of the Supplement gives
the details of the identity and ancestry checks.

\subsection{Callable regions}\label{sec:callable}

For the in-house exomes, callability is read from the genome VCF files, which report every position of the
target: a position of the padded exons is callable in a call set if it is covered by a record that passed the
filters of the caller, with depth at least 10 and Strelka2 genotype quality (GQX) at least 20. For the NYGC
genomes, a position is callable if at least 10 reads with mapping and base quality of at least 20 cover it. For
each series (2023 run, 2025 run, NYGC calls), the positions callable in at least 90\% of its call sets form the
mask of the series, the set of positions to which an analysis can be restricted. The intersection of the three
masks, which we call the callable mask, covers 2.33 of the 4.27 megabases of padded exons, about 55\%. It is used in a sensitivity analysis of the scores; the transmission analysis is restricted to the intersection of
the masks of the two in-house runs (Section~\ref{sec:tdt}).

\subsection{Variant annotation and weights}\label{sec:annotation}

Variants were annotated with the Ensembl Variant Effect Predictor (VEP), version 113 \citep{mclaren2016vep}, with the
AlphaMissense pathogenicity score \citep{cheng2023alphamissense}, the SpliceAI delta scores
\citep{jaganathan2019spliceai} and, from gnomAD version 4.1 \citep{karczewski2020gnomad}, the LOFTEE classification
of predicted loss-of-function variants and the maximum allele frequency over the gnomAD populations
(\texttt{MAX\_AF}). Only single-nucleotide variants at biallelic sites, with a single alternative allele, are scored. Insertions and deletions are
excluded by design, since their calls are much less reliable than those of single-nucleotide
variants and differ more between calling pipelines. Multiallelic sites are excluded since the weight
cannot be attributed to the allele actually carried.

Each variant--transcript pair receives a weight $w\in[0,1]$ by the first
applicable rule of Table~\ref{tab:weights} (details in Section~\ref{supp:scores} of the Supplement). The weight of variant $v$ in gene $g$, $w_{vg}$, is the
maximum over the transcripts of $g$ retained by the following rule. Candidate transcripts are the
protein-coding transcripts with a complete coding sequence, that is, with both the start and the end of the
coding region annotated; for genes with no complete transcript expressed at 0.1 transcripts per
million (TPM) or more in liver, all protein-coding transcripts are candidates. Among the candidates,
the transcripts expressed in liver according to the Genotype-Tissue Expression project (GTEx) \citep{gtex2020} are retained:
$\log(1+\mathrm{TPM}) \ge \max \log(1+\mathrm{TPM}) - 0.3$, where the maximum is taken over the
candidate transcripts of the gene, and $\mathrm{TPM}\ge 0.1$. The restriction to complete transcripts
prevents a highly expressed fragment from excluding the full-length transcript under the relative rule.

\begin{table}
\caption{Weight of a variant--transcript pair: the first applicable rule is used.}\label{tab:weights}
\begin{tabular}{@{}ll@{}}
\toprule
Annotation & Weight $w$ \\
\midrule
High-confidence predicted loss of function (LOFTEE) & 1 \\
Low-confidence predicted loss of function (LOFTEE) & 0.5 \\
Start lost or stop lost & 0.7 \\
Missense & AlphaMissense pathogenicity (0.5 if missing) \\
Splice donor, acceptor or region & maximum SpliceAI delta score (0 if missing) \\
Any other consequence & 0 \\
\bottomrule
\end{tabular}
\end{table}

\subsection{Gene scores}\label{sec:scores}

The hypomorphic score of individual $i$ in gene $g$ is
\begin{equation}\label{eq:score}
Y_{ig} = \sum_{v \in \mathcal{V}_i} w_{vg}\, \mathbf{1}[v \in \mathcal{A}],
\end{equation}
where $\mathcal{V}_i$ is the set of distinct variants carried by individual $i$, each counted once
irrespective of zygosity, and $\mathcal{A}$ the set of variants admitted by a frequency criterion. For the 10 analysed
genes on chromosome X, a hemizygous male and a heterozygous female carrier of the same variant therefore have the
same score. Since the weights
include predicted loss-of-function variants, the term hypomorphic refers here to a predicted reduction of protein
function, partial or complete. The primary score admits variants with $\texttt{MAX\_AF}<0.05$ or absent from gnomAD (\texttt{h\_af05}); two sensitivity
versions admit variants with $\texttt{MAX\_AF}<0.01$ or absent (\texttt{h\_rare}) and all variants
(\texttt{h\_all}). The 5\% cap is a compromise between the two alternatives: without a cap, the score of some genes
is dominated by common variants carried by most individuals, parents included, whereas the 1\% cap leaves too few
carriers for gene-level contrasts in a cohort of this size. The cap also defines the genetic model that the
score addresses. Under Hardy--Weinberg equilibrium, the incidence of a fully penetrant recessive disorder is the sum
over its genes of the squared combined frequencies of their causal alleles. For progressive familial intrahepatic
cholestasis, with an incidence between 1 in 50,000 and 1 in 100,000 births \citep{davitspraul2009pfic}, the causal
alleles of each gene therefore have a combined frequency of at most $(1/50{,}000)^{1/2}$, about 0.45\%, so an allele
with a frequency of a few per cent cannot be sufficient for disease. The score therefore measures the burden of heterozygous hypomorphic variants, as in
a model of susceptibility or of modification of the phenotype, rather than the presence of Mendelian causal genotypes,
which require an analysis of each case for biallelic genotypes, with both copies of the gene altered; \texttt{h\_rare} is the version closest to the Mendelian model.

Every version admits the variants absent from gnomAD, whose number differs between call-set series: the mean
number of weighted absent variants per call set was 1.71 in the 2023 run, 1.24 in the 2025 run, 2.06 in the phase 3
exomes and 0.12 in the NYGC calls, whereas the contribution of the variants present in gnomAD is similar across
series. Part of the difference is technical, since the phase 3 exomes and the NYGC genomes are the same
individuals. Part is structural: the 1000 Genomes individuals contributed to gnomAD, so their true private variants
are present in gnomAD by construction, whereas those of the cohort are not. Absence from gnomAD therefore has a
different meaning in the cohort and in the public controls. For each version we also compute a twin score
restricted to variants present in gnomAD, which is biased in favour of the controls and is used only to label
candidates (Section~\ref{sec:labels}).

The synonymous count $S_{ig}$, the negative control of Section~\ref{sec:calibration}, is the number of synonymous
variants of gene $g$ carried by individual $i$ that have weight zero in every retained transcript, under the same
frequency criterion.

In each analysis, genes with no carrier of the analysed score are removed, since under complete separation their
Bernoulli-part effects are not identified: with \texttt{h\_af05}, 498 of the 621 genes are retained.

\subsection{Gene network and gene covariates}\label{sec:network}

The network was built in three steps. (i) \emph{Seeds}: 236 genes, the union of three
sources. The first is a list of 223 cholestasis genes obtained from an earlier release of the Monarch Initiative
knowledge graph \citep{putman2024monarch}. The second is the set of genes associated with the disease in the current
release, which adds six genes absent from that list. The third is a list of 18 genes indicated by the clinical
collaborators. (ii) \emph{Interactors}: the first-shell expansion of
the seeds in STRING \citep{szklarczyk2023string} with a combined score of at least 0.15, up to the maximum of 500
interactors allowed by the expansion. The neighbourhood, co-occurrence, co-expression, experimental and
curated-database channels were used. The text-mining and gene-fusion channels were excluded, as we considered
them the least reliable evidence of a functional association. Text mining, in particular, records the co-mention
of two genes in the literature, which does not imply a functional association and favours well-studied genes,
including those already linked to cholestasis, so that the network would partly reproduce the knowledge from which
the seeds were drawn.
(iii) \emph{Expression}: interactors whose most expressed transcript reaches 1~TPM in liver (GTEx) were
retained, whereas seeds were retained irrespective of expression. The resulting network has 621 genes
(236 seeds and 385 interactors). The graph used in the model is the unweighted graph of the STRING
associations among the genes of the analysis set; for the 498 genes of the primary score it has 16,814 edges,
median degree 58 and two isolated genes, which are retained. The associations were exported from STRING
version 12.0 on 28 July 2026.
Section~\ref{supp:network} of the Supplement gives the details.

Three gene-level covariates enter the model. The first is the logarithm of the coding-sequence length, stop codon
included, of the most expressed complete protein-coding transcript in liver (GTEx median TPM of 0.1 or more; Ensembl
release 113). Completeness and expression are the criteria of the transcript rule of the scores
(Section~\ref{sec:annotation}), which may retain several transcripts of a gene, whereas the covariate requires a
single length. For 29 of the 621 genes, all of them seeds, no transcript meets these criteria, and the Ensembl
canonical transcript is used. The second covariate is the number of Hallmark gene sets of the Molecular Signatures
Database (MSigDB) that contain the gene \citep{liberzon2015}, and the third is the loss-of-function observed/expected upper bound fraction (LOEUF) of the gnomAD v4.1
constraint table, downloaded on 29 May 2026 \citep{karczewski2020gnomad}. Missing values are imputed with the median over the 621 genes; each
covariate is standardised within the analysis set. Coding-sequence length adjusts for the number of
positions at which a variant can occur. LOEUF, a measure of the depletion of loss-of-function variants in the
population, adjusts for selective constraint, which lowers the frequency of damaging variants in a gene. The
number of Hallmark sets is a proxy for pleiotropy, the involvement of a gene in several processes, which
exposes its damaging variants to selection through more than one function. With these properties in the predictor, the common field
describes the part of the baseline burden of a gene that they do not explain.

\section{Model}\label{sec:model}

\subsection{Hurdle likelihood}\label{sec:likelihood}

Let $i=1,\dots,n$ index individuals, $g=1,\dots,G$ genes and $k(i)\in\mathcal{K}$ the group of
individual $i$, with $\mathcal{K}=\{\GI,\GII,\GIII,\GIVa\}$, or $\{\GXII,\GIII,\GIVa\}$ when the probands are
pooled. Let $Y_{ig}$ be the score \eqref{eq:score} of individual $i$ in gene $g$ and $Z_{ig}=\mathbf{1}[Y_{ig}>0]$ the
indicator that the individual carries at least one weighted variant in the gene. The score follows a hurdle model with
two parts, a Bernoulli part for $Z_{ig}$ and a Gamma part for the positive scores, identified by the superscripts
$\B$ and $\G$:
\begin{align}
\pr(Z_{ig}=1) &= \pi_{ig}, & \logit \pi_{ig} &= \eta^{\B}_{ig}, \label{eq:bern}\\
Y_{ig} \mid Z_{ig}=1 &\sim \mathrm{Gamma}\left(\kappa,\ \kappa/\mu_{ig}\right), & \log \mu_{ig} &= \eta^{\G}_{ig},
\label{eq:gamma}
\end{align}
where the Gamma distribution is parametrised by shape $\kappa$ and rate $\kappa/\mu_{ig}$, so that
$\E(Y_{ig}\mid Z_{ig}=1)=\mu_{ig}$. The two linear predictors have the same structure,
\begin{equation}\label{eq:predictor}
\eta^{p}_{ig} = \alpha^{p} + \bx_g^\top \bgamma^{p} + \beta^{p}_{k(i)} + \lambda^{p} r_i + b^{p}_i
+ u^{p}_g + \theta^{p}_{k(i)g} + r_i\, e^{p}_g, \qquad p\in\{\B,\G\},
\end{equation}
but every term is specific to its part. Here $\alpha^p$ is an intercept, $\bx_g$ the vector of gene
covariates (Section~\ref{sec:network}) with coefficients $\bgamma^p$, $\beta^p_k$ a group effect with $\beta^p_{\GI}=0$ (or $\beta^p_{\GXII}=0$), $r_i$ the indicator of
an in-house call set from the 2025 run, with coefficient $\lambda^p$ and gene-specific deviation $e^p_g$, $b^p_i$
an individual effect, $u^p_g$ the common gene field and $\theta^p_{kg}$ the deviation of gene $g$ in group $k$.

The hurdle separates two aspects of the burden of a gene. The Bernoulli part describes whether an
individual carries any weighted variant in the gene; the Gamma part describes how much weight the
carriers accumulate, which depends on the number of variants carried and on their predicted effect. The
individual effects $b^p_i$ absorb individual differences in the total burden, including those due to
sequencing depth and calling sensitivity, which act on all genes of an individual. The run terms absorb
differences between the two in-house runs, both overall and gene by gene, so that the contrasts involving the
parents, most of whom were sequenced in 2025, are not driven by the capture differences between runs.

\subsection{Latent fields and priors}\label{sec:priors}

\paragraph{Common gene field} In each part, $\bu^p=(u^p_1,\dots,u^p_G)^\top$ describes the baseline burden of
each gene beyond the covariates. Three forms are considered, and the form may differ between parts. The ICAR form
\citep{besag1991} on the network graph, with density
\begin{equation}\label{eq:icar}
f(\bu^p \mid \tau^p_u) \propto \exp\Bigl\{-\frac{\tau^p_u}{2} \sum_{g\sim h} \bigl(u^p_g-u^p_h\bigr)^2\Bigr\},
\end{equation}
where the sum runs over the pairs of genes $g\sim h$ connected by an edge, each pair counted once. The field is scaled so that the geometric mean of the marginal variances within each
connected component equals one \citep{sorbye2014}, with a sum-to-zero constraint on each connected component
of more than one gene. The scaling gives the precision $\tau^p_u$ the same interpretation as that of the
independent form, $u^p_g\sim\mathcal{N}(0,1/\tau^p_u)$, so that the same prior can be used for both and the
comparison between them reflects the network structure rather than the scale of the prior. Isolated genes, which
are components of size one, receive independent effects $\mathcal{N}(0,1/\tau^p_u)$ without constraint, the
convention of R-INLA for disconnected graphs \citep{frenisterrantino2018disconnected}; in the primary analysis
sets the graph has one component of 496 genes and two isolated genes. The BYM2 form \citep{riebler2016} is the sum of a scaled ICAR and an independent
component, $u^p_g = (\tau^p_u)^{-1/2}\{\sqrt{\varphi^p}\, s^p_g + \sqrt{1-\varphi^p}\, v^p_g\}$, where $(s^p_1,\dots,s^p_G)$
follows the scaled ICAR form with unit precision, $v^p_g\sim\mathcal{N}(0,1)$ independently, and the mixing parameter
$\varphi^p\in[0,1]$ is the share of the variance of the field that is structured on the network. The common field smooths the baseline burden, not the group contrasts: a gene whose network neighbours carry
many weighted variants is expected to carry many as well, in every group. In the application the BYM2
form is used in both parts, as selected in Section~\ref{sec:fit}; its mixing parameter estimates, part by part,
how much of the baseline burden follows the network instead of assuming it.

\paragraph{Group deviations} For every group $k$, including the reference group of the fixed effects,
$\theta^p_{kg}\sim\mathcal{N}(0,1/\tau^p_k)$ independently over genes and groups, with a precision for each group
and part. Since every group has its own deviations, the deviations and the common field are separated only
by the prior; the contrasts between groups (Section~\ref{sec:contrasts}) are identified by the data. The
deviations are independent between the two parts, so that the Bernoulli and the Gamma contrasts of a gene can
have different signs.

\paragraph{Other terms and priors} The individual effects and the gene-specific run deviations are independent
Gaussian terms, $b^p_i\sim\mathcal{N}(0,1/\tau^p_b)$ and $e^p_g\sim\mathcal{N}(0,1/\tau^p_e)$. Each standard deviation $\sigma=\tau^{-1/2}$ of a Gaussian term has
a penalised-complexity prior \citep{simpson2017pc} with $\pr(\sigma>1)=0.01$; the BYM2 mixing parameter has a
penalised-complexity prior with $\pr(\varphi<0.5)=0.5$. The Gamma shape $\kappa$ and the fixed effects have the
default priors of R-INLA: $\kappa\sim\mathrm{Gamma}(1,0.01)$ (shape and rate), and $\mathcal{N}(0,1000)$ for every
fixed effect, including the part-specific intercepts, which enter the model as covariates.

\paragraph{Alternatives} Four alternatives were fitted and are reported in Section~\ref{sec:fit} and in the
Supplement. (i) \emph{Copied deviations}, shared between the parts through scaled copies,
$\theta^\G_{kg}=\rho_k\theta^\B_{kg}$. The copy model assumes that a gene departs from the group-wide difference
in the same direction in carrier frequency and in score among carriers. If $\rho_k<0$, a single deviation is
informed in opposite directions by the two parts, so that a gene with more carriers and higher scores in one
group, the pattern expected of a disease gene, can receive a deviation of either sign. For any sign of
$\rho_k$, the copy model is also incompatible with the negative-control calibration of Section~\ref{sec:calibration},
which subtracts from each Bernoulli contrast the contrast of a Bernoulli model for carrying any synonymous variant:
under the copy model the Bernoulli deviations are informed by the scores among carriers as well, and the
synonymous variants, which have zero weight, provide no counterpart to this information. For these reasons the primary model has
independent deviations. (ii) \emph{ICAR deviations}, which impose network smoothing on the group contrasts themselves.
(iii) \emph{Deviations with two or three precisions}, separate for the seed genes, the genes added
by the network expansion and, with three, the diagnostic genes of the \GI\ probands. (iv) \emph{Forms of
the common field}: ICAR, independent and BYM2, with the same form in both parts or a different form in each.

\subsection{Computation}\label{sec:computation}

The model is a latent Gaussian model with hyperparameters $\boldsymbol\psi$ comprising the precisions
of the Gaussian terms, the BYM2 mixing parameters and the Gamma shape, and it is fitted with integrated nested
Laplace approximations \citep{rue2009inla} in R-INLA \citep{vanniekerk2023inla} (version 26.8.7), with the simplified Laplace strategy.
The two parts are fitted jointly as a model with two likelihoods, in which the Bernoulli part uses all
$nG$ individual--gene pairs and the Gamma part the pairs with $Y_{ig}>0$; the parts share no latent term, so
the joint fit is equivalent, up to the numerical integration over the hyperparameters, to two separate fits with
common computational settings. For models of this kind,
the search for the posterior mode of $\boldsymbol\psi$ can reach different modes from different starting points,
with differences of up to several hundred units in the log marginal likelihood, even when every search reports
success. Each model is therefore fitted three times: with the default optimiser settings,
with a tighter tolerance ($10^{-4}$) and two restarts, and with the same robust settings from initial
log-precisions of zero; the fit with the largest marginal likelihood is retained. From the retained fit, $M=1000$ joint samples of the latent field and the hyperparameters are drawn;
all gene-level quantities of Section~\ref{sec:inference} are computed from these samples. A fit of the primary
model to 192 individuals and 498 genes takes 8 to 22 minutes with 8 threads. Section~\ref{supp:computation} of the Supplement
gives the details.

\section{Inference}\label{sec:inference}

\subsection{Gene-level contrasts}\label{sec:contrasts}

The contrast of group $l$ against group $k$ in gene $g$ and part $p$ is
\begin{equation}\label{eq:contrast}
c^{p}_g = \theta^p_{lg} - \theta^p_{kg}.
\end{equation}
The two groups are left implicit in the notation and are stated in the text for each contrast. Contrasts are
oriented so that $l$ is the group expected to carry less burden: controls against probands, parents against
probands. In the Bernoulli part, for individuals with the same individual effect and from the same run, the log
odds of carrying a weighted variant in gene $g$ differ between group $l$ and group $k$ by
$(\beta^\B_l-\beta^\B_k)+c^{\B}_g$. The first term is the logarithm of the group-wide odds ratio, that of a gene
whose deviations are equal in the two groups, so $\exp(c^\B_g)$ is the ratio of the odds ratio in gene $g$ to the
group-wide odds ratio: the contrast is the departure of gene $g$ from the group-wide difference. In the same way,
$\exp(c^\G_g)$ is the ratio of the ratio of mean scores among carriers in gene $g$ to the group-wide ratio
$\exp(\beta^\G_l-\beta^\G_k)$. The posterior probability
\begin{equation}\label{eq:Pg}
P^p_g = \pr(c^p_g < 0 \mid \mathbf{y}) \approx \frac{1}{M}\sum_{t=1}^{M} \mathbf{1}\bigl[c^{p(t)}_g<0\bigr]
\end{equation}
is then the probability that gene $g$ carries more burden in group $k$ than the group-wide difference implies,
in the examples above an excess in the probands; $\mathbf{y}$ denotes the data and $c^{p(t)}_g$ the contrast in the $t$-th of the $M$ posterior
samples (Section~\ref{sec:computation}). The primary contrasts are \GIVa\ against \GI\
in the set with separate proband groups and \GIVa\ against \GXII\ in the set with pooled probands; \GIVa\ against
\GII\ is reported for the undiagnosed probands. The within-cohort contrasts are \GIII\ against \GI, \GII\ and
\GXII, and \GII\ against \GI; the contrast \GIVa\ against \GIII\ compares the unaffected parents with the
controls.

\subsection{Candidates and selection}\label{sec:selection}

A gene is a \emph{candidate} in a contrast and part if $P^p_g\ge 0.90$. The candidate list of a contrast, part
and direction is calibrated by the label-permutation null of Section~\ref{sec:permutation}: its empirical false
discovery rate is the mean number of candidates under permutation divided by the observed number. A stricter
\emph{selection} retains the genes with $P^p_g\ge 0.95$; the Bayesian false discovery rate of the selected list
\citep{newton2004}, the mean of $1-P^p_g$ over its genes, is then at most 0.05. In the direction of a control
excess the same definitions apply to $1-P^p_g$.
The threshold 0.90 for candidates is deliberately inclusive. In small cohorts the selection rule is
met by very few genes, and the list is intended for review by clinical geneticists, for whom a false positive
costs one review and a missed gene a possible diagnosis; doubts are attached to the candidates as labels
(Section~\ref{sec:labels}) rather than used to remove them.

\subsection{Negative-control calibration}\label{sec:calibration}

Synonymous variants with zero hypomorphic weight are exposed to the same technical determinants of
detection as hypomorphic variants of the same gene, including coverage, capture efficiency and calling
sensitivity, but are assumed to be unrelated to disease. Let $Z^S_{ig}=\mathbf{1}[S_{ig}>0]$. The
negative-control model is a Bernoulli model for $Z^S_{ig}$ with the linear predictor of the Bernoulli
part of the hurdle model, \eqref{eq:predictor} with $p=\B$, and its own parameters. It yields the
synonymous contrast $c^S_g$ and the calibrated contrast
\begin{equation}\label{eq:delta}
\delta_g = c^\B_g - c^S_g.
\end{equation}
Both terms are logarithms of ratios of odds ratios between the same two groups, the first for carrying any
hypomorphic weight in gene $g$ and the second for carrying any synonymous variant in $g$. A difference between the
groups that affects the detection of both classes of variants equally, as a technical difference would, cancels in
$\delta_g$. The posterior of $\delta_g$ is
approximated by differences of independent posterior samples of the two models. A gene retained by the selection
rule in the Bernoulli part, in the direction of case excess, is assigned to tier 1 if it is also selected on $\delta_g$, to tier 2 if it is not and
$P^S_g=\pr(c^S_g<0\mid\mathbf{y})<0.95$, and to tier 3 if $P^S_g\ge 0.95$, in which case the synonymous contrast
moves in the same direction and a technical origin is plausible.

The calibration removes technical differences that act on the two classes of variants in the same way
within a gene. It does not remove differences that act on one class more than on the other. A calling
artefact that adds or removes rare calls is an example. The hypomorphic weight is concentrated on the rarest
variants, whereas the synonymous variants admitted by the same frequency criterion are on average more frequent,
so such an artefact changes the hypomorphic contrast more than the synonymous one. The harmonised calling, the callable masks and the call-set
label address such differences.

\subsection{Labels}\label{sec:labels}

Each candidate carries the following labels, none of which removes it from the list.
\emph{Call-set dependent}: in the 103 control individuals present in both control series, the analysed score
differs between the NYGC calls and the phase 3 exomes (carrier status for the Bernoulli part, exact McNemar
test; score among individuals who are carriers in both series for the Gamma part, Wilcoxon signed-rank test;
$p<0.05$). \emph{Possibly artefactual}: the posterior probability of the same direction is below 0.80 with the
twin score restricted to variants present in gnomAD; since that score is biased in favour of the controls
(Section~\ref{sec:scores}), the label is a caution, not evidence against the gene. \emph{Replicated}: the
corresponding contrast against the cardiology controls \GIVb\ has the same sign. \emph{Strict}: the posterior
probability of the same direction is at least 0.80 with the strict definition of \GI. \emph{Mask}: the candidate
does not reach 0.90 with the scores restricted to the callable mask (Section~\ref{sec:callable}). \emph{Ancestry}: the
posterior probability of the same direction falls below 0.80 in the primary model without the seven founders outside
the range of the TSI controls (Section~\ref{sec:qc}). \emph{Network dependent}: the candidate does
not reach 0.90 with an independent common field.

\subsection{Transmission and de novo events}\label{sec:tdt}

Under Mendelian inheritance, each allele of a heterozygous parent is transmitted to a child with probability 1/2,
so an excess of transmissions of qualifying variants to affected children is evidence of association that is
internal to the families and therefore not affected by population structure \citep{spielman1993tdt}. In the 20
families with both parents sequenced, a qualifying variant is a single-nucleotide variant with
positive weight admitted by the score version, at an autosomal position inside the intersection of the callable
masks of the two in-house runs. A heterozygous parental variant is transmitted ($T$) if the affected child carries
it and untransmitted ($U$) otherwise; homozygous parental variants are not informative; if both parents are
heterozygous, a heterozygous child contributes one $T$ and one $U$, a homozygous child two $T$ and a non-carrier
child two $U$. Variants carried by the child and by neither parent are counted as candidate de novo events and do
not enter the transmission counts. Both affected siblings of the quartet are included. Aggregated over the panel or over the
candidate genes, the counts and their weighted sums are compared with a null that exchanges, independently for
each parent and gene, the transmitted and untransmitted alleles of all qualifying variants of that parent in the
gene (10,000 permutations), which accounts for the unknown phase \citep{spielman1993tdt,he2014rvtdt}. Synonymous
variants under the same rule are analysed in the same way as a negative control. With 20 families the power for
single genes is low, and the absence of over-transmission is not evidence against a candidate.

\subsection{Within-cohort evidence and the two-level rule}\label{sec:twolevel}

The case--control contrasts compare the in-house cohort with external controls. Any difference between the
two that is not specific to the disease affects the unaffected parents as much as the probands. Such differences
include population structure among rare variants, which common-variant $F_{\mathrm{ST}}$ does not detect
\citep{mathieson2012}; technical effects shared by every in-house call set; and the variance inflation due to
relatedness within families. The contrast \GIVa\ against \GIII\ is exposed to all of them but is not expected to
carry the disease signal. It is therefore a negative control in the epidemiological sense, a comparison that shares
the sources of bias of the comparison of interest but not its causal effect \citep{lipsitch2010}. The exception is
that the parents are enriched for inherited risk alleles: each parent of a child with a recessive disorder carries
one of the two causal alleles, so in a recessive disease gene the parents show an attenuated form of the signal of
the probands rather than none. In the model, however, this contrast is not independent of the primary
one: the contrasts of \GI\ and of \GIII\ with \GIVa\ share the deviation of \GIVa. Since the deviations of the
parents are shrunk almost to zero, and those of \GI\ much more than those of \GIVa\ in the Bernoulli part
(Section~\ref{sec:fit}), the shared deviation dominates the contrast of the parents in both parts and that of \GI\
in the Bernoulli part. The negative
control is therefore read on the model-free per-individual totals (Section~\ref{sec:descriptive}), and the model's
contrast is reported with this caveat. Evidence specific to the disease should come from within the cohort.

Case--control, transmitted and de novo evidence on the same gene have been combined before, notably in the
Bayesian model of \citet{he2013tada}, which joins the three sources in a single Bayes factor for each gene. We
combine them in a two-level rule, which keeps the case--control evidence, exposed to the differences above,
separate from the within-cohort evidence and records the route of the latter. \emph{Level 1}: the gene is a case-excess candidate
($P^p_g\ge 0.90$ in either part) in a primary case--control contrast (\GIVa\ against \GI\ or \GIVa\ against
\GXII; \GIVa\ against \GII\ for the list submitted to the clinical geneticists). \emph{Level 2}: the gene has
within-cohort support of at least one of three kinds: (a) the probands carry more burden than the parents,
$P^p_g\ge 0.90$ in either part of the contrast of \GIII\ against the same proband group; (b) qualifying variants
are over-transmitted from heterozygous parents to affected children (Section~\ref{sec:tdt}), with one-sided
exact binomial $p<0.05$ for $T$ against $U$, half counts being
rounded against over-transmission; (c) at least one candidate de novo qualifying variant is found in an
affected child. Route (c) was included so as not to discard de novo dominant genes, which route (b) cannot
detect; the simulation of Section~\ref{sec:simulation} shows its cost.

The two levels share the probands whose parents are sequenced: such a proband carries a parental variant
because it was transmitted, so a gene is selected at level 1 more easily when its transmissions happen to favour
the affected children, and a transmission test applied only to the selected genes is anti-conservative. The rule
is therefore calibrated by a transmission-randomisation null on the real data, a form of gene dropping
\citep{maccluer1986genedropping}. In each of 100 replicates, independently for each parent, affected child and
gene, the transmitted and the untransmitted parental haplotypes are exchanged with probability 1/2. The phase is
taken from the trio, and where both parents and the child are heterozygous the parental origin of the child's
allele is assigned at random. Candidate de novo events, sites with Mendelian inconsistencies, sex chromosomes, the
probands without sequenced parents and all other individuals are kept as observed. The scores of the children are
recomputed, the primary model is refitted, and the whole rule, level 1 included, is reapplied with the
transmissions and de novo events of the same replicate. The list false discovery rate of level 2 is the mean
number of genes reaching it under this null divided by the observed number. For a single gene, the transmission
test conditional on its selection at level 1, in the sense of selective inference \citep{fithian2014}, is obtained
by enumerating the $2^{T+U}$ equally likely configurations of its $T+U$
informative transmissions, refitting the model to each, and taking the share of the configurations selected at
level 1 whose number of transmissions is at least the observed one. Two simpler nulls are reported for
comparison: the permutations of the main scheme (Section~\ref{sec:permutation}) with the observed transmissions,
which keep the family support of a gene with real over-transmission and therefore count the observed signal, and
the same permutations with the transmissions redrawn as $T^\ast\sim\mathrm{Binomial}(T+U,1/2)$ independently of
the selection. A version of the rule in which family support comes only from the affected children who do not
enter the level-1 contrast is reported as a check. Section~\ref{supp:tnull} of the Supplement gives the details of the
replicates and of the enumeration.

\subsection{Permutation null}\label{sec:permutation}

Group labels are permuted 100 times, the primary model is refitted to each permuted data set once, with the
robust optimiser settings, and the candidate and selection rules are reapplied. In the \emph{main} scheme, the
members of the families with sequenced parents keep their labels, and the labels of the remaining, unrelated
individuals are permuted among all groups. In the \emph{cases} scheme, used for the contrasts among in-house
groups, the in-house labels are permuted within sequencing run, with the controls fixed. When the controls differ
from the cases in sequencing technology, permuting labels across the two sources distributes the technical
difference over both permuted groups, so that the permutation null contains less technical signal than the
observed contrast; the same holds for any other difference between the cohort and the controls. The permutation
null calibrates against chance, not against such differences.

\subsection{Network clustering}\label{sec:clustering}

Since the group deviations are independent a priori, clustering of the contrasts on the network is not
imposed by the model and can be tested. The statistics are computed for the contrasts of the Bernoulli part. For
every contrast, the global Moran statistic \citep{moran1950} of the gene-level contrasts on the network graph is
computed on each joint posterior sample, which gives its posterior mean. For the test, the statistic of the
probit-transformed probabilities $\Phi^{-1}(P^\B_g)$, where $\Phi$ is the standard normal distribution function and
the probabilities are truncated to $[0.0005, 0.9995]$, the resolution of 1000 samples, is compared with its
distribution over the permutation fits of the same set, which gives a one-sided $p$-value. The local Moran
statistic \citep{anselin1995}, computed on the joint posterior samples, gives for each gene the probability that it
belongs to a cluster of genes with contrasts of the same sign. For
each contrast with at least three candidates, the number of network edges among the candidates is compared with
10,000 random gene sets of the same size drawn within deciles of degree.

\subsection{Model checking and comparison}\label{sec:checking}

Posterior predictive checks compare, in every cell defined by group and sequencing run, the observed
proportion of zero scores and the observed mean of the positive scores with their posterior predictive
distributions; a model passes if every observed statistic lies inside the central 95\% predictive
interval. Models fitted to the same individuals and the same score are compared by the widely applicable information criterion (WAIC)
\citep{gelman2014waic}. Since the parts share no latent term, the pointwise contributions to WAIC of the
Bernoulli and Gamma observations can be summed separately, which gives a WAIC for each part and allows the
form of the common field to be assessed part by part; standard errors of WAIC differences are computed from the
pointwise differences. Marginal likelihoods are not compared between intrinsic and proper forms of the common
field, since the normalising constant of the intrinsic field makes such comparisons unreliable.

We consider network structure supported if the ICAR or the BYM2 form of the common field improves WAIC over the
independent form by more than two standard errors of the difference and the posterior mean of the Bernoulli-part
BYM2 mixing parameter exceeds 0.5 with lower 95\% limit above 0.2.

As a positive control, \gene{ABCB4}, the diagnostic gene of several \GI\ probands, is expected to have
$P^p_g>0.5$ for the contrasts of \GII, \GIII\ and the controls against \GI, in both parts. The check is not a
decision rule.

\section{Simulation study}\label{sec:simulation}

\subsection{Design}\label{sec:sim_design}

To assess the candidate rule and the two-level rule on data with the structure of the application, we added
signals of known form to the real \texttt{h\_af05} scores of the primary set and refitted the primary model. To
spike a gene, we choose a set of individuals and add to their score in that gene a weight drawn from the positive
scores of the external controls, which approximate the weight of one variant: non-carriers become carriers, and
carriers receive a higher score. In the two high-weight arms, the weight is drawn from the upper quartile of the
same distribution.

Each simulated data set has 24 spiked genes, four in each of six arms; Table~\ref{tab:sim_arms} gives for each arm
the signal, its carriers and the behaviour expected of the two-level rule. Every arm
creates an excess of burden in the probands relative to the external controls, so every spiked gene can reach
level 1; the arms differ in the evidence they create within the cohort. In the de novo and recessive arms the
signal is specific to the disease, and a correct two-level rule should pass the gene. In the cohort-level arms the
in-house individuals carry the excess irrespective of disease status, as they would with a difference in
population structure between the cohort and the controls; the parents share it, and the rule should reject the
gene. The technical arm reproduces a call-set artefact, which the rule should also reject, although its calls in
the children of sequenced parents look like de novo events.

The effect $m\in\{2,4,6\}$ is the number of spiked probands in each proband group, 8, 16 and 24\% of \GI. In the
cohort-level and technical arms, individuals carry the spiked variant with probability $m/25$, where 25 is the
size of \GI, so that the expected number of carriers is comparable across arms. In the cohort-level arms the
variant is drawn for the founders, the in-house individuals whose parents are not sequenced (the parents and the
probands without sequenced parents). A proband with sequenced parents inherits each parental variant with
probability 1/2. There are 10 replicates per effect, 30 data sets, each fitted in two sets, HF with separate proband groups and PF
with pooled probands (Section~\ref{sec:sets}), 60 fits in all. Spiked probands of the de novo and recessive arms are drawn from the families with a single
affected child. Within each data set, the target genes are drawn among the genes with no evidence of a group
difference in the real data (posterior probabilities between 0.10 and 0.90 in both parts of the primary and
within-cohort contrasts) and outside the diagnostic genes of the \GI\ probands; the other genes are not modified.
The criterion was evaluated in the fits with the ICAR field in both parts; all 351 target genes, spiked 720 times
in the simulation, also meet it under the primary model. An additional arm, with the signal in the score among
carriers, was simulated separately and is described with its results (Section~\ref{sec:sim_results}).

\begin{table}
\caption{Arms of the simulation. $m$: spiked probands in each proband group. Routes of level 2
(Section~\ref{sec:twolevel}): (a) probands above parents, (b) over-transmission, (c) candidate de novo
event.}\label{tab:sim_arms}
\settowidth{\simarmw}{Cohort-level,}
\begin{tabularx}{\textwidth}{@{}>{\raggedright\arraybackslash}p{\simarmw}>{\raggedright\arraybackslash}X>{\raggedright\arraybackslash}Xl@{}}
\toprule
Arm & Signal & Carriers of the spiked variant & Expected at level 2 \\
\midrule
De novo & Dominant disorder: a heterozygous variant absent from both parents & $m$ probands of \GI\ and $m$ of \GII &
Pass via (a) or (c) \\
\addlinespace
De novo,\newline high weight & As de novo, with weights from the upper quartile & As de novo & Pass via (a) or (c) \\
\addlinespace
Recessive & Recessive disorder: two variants of the gene, one from each parent (compound heterozygosity) & $m$
probands of \GI\ and $m$ of \GII; each sequenced parent carries one of the two variants and transmits it & Pass via
(a) or (b) \\
\addlinespace
Cohort-level & Difference between the cohort and the controls, unrelated to the disease & In-house founders with
probability $m/25$; their children inherit each variant with probability 1/2 & Reject \\
\addlinespace
Cohort-level,\newline high weight & As cohort-level, with weights from the upper quartile & As cohort-level & Reject \\
\addlinespace
Technical & Call-set artefact, private to one individual and not inherited & Every in-house individual,
independently, with probability $m/25$ & Reject \\
\bottomrule
\end{tabularx}
\end{table}

\subsection{Results}\label{sec:sim_results}

\begin{table}
\caption{Semi-synthetic simulation: proportion of spiked genes detected ($P\ge 0.90$ in either part of the
primary contrast) and, among the detected genes, proportion reaching level 2, by arm and effect $m$ (spiked
probands per group). First value: separate proband groups (\GIVa\ against \GI); second value: pooled probands
(\GIVa\ against \GXII). 40 spiked genes per cell; primary model.}\label{tab:sim}
\begin{tabular}{@{}lcccccc@{}}
\toprule
& \multicolumn{3}{c}{Detected} & \multicolumn{3}{c}{Level 2 among detected} \\
Arm & $m=2$ & $m=4$ & $m=6$ & $m=2$ & $m=4$ & $m=6$ \\
\midrule
De novo & 0.05 / 0.05 & 0.63 / 0.85 & 0.93 / 0.98 & 1.00 / 1.00 & 1.00 / 1.00 & 1.00 / 1.00 \\
De novo, high weight & 0.03 / 0.10 & 0.65 / 0.88 & 1.00 / 1.00 & 1.00 / 0.75 & 1.00 / 1.00 & 1.00 / 1.00 \\
Recessive & 0.25 / 0.23 & 0.90 / 0.88 & 1.00 / 1.00 & 0.70 / 0.56 & 0.72 / 0.77 & 0.90 / 1.00 \\
Cohort-level & 0.23 / 0.28 & 0.83 / 0.85 & 0.95 / 0.98 & 0.11 / 0.00 & 0.06 / 0.15 & 0.08 / 0.21 \\
Cohort-level, high weight & 0.18 / 0.18 & 0.78 / 0.90 & 0.95 / 0.95 & 0.00 / 0.00 & 0.06 / 0.11 & 0.11 / 0.32 \\
Technical & 0.10 / 0.13 & 0.80 / 0.83 & 0.95 / 1.00 & 0.75 / 1.00 & 1.00 / 1.00 & 1.00 / 1.00 \\
\bottomrule
\end{tabular}
\end{table}

Table~\ref{tab:sim} summarises detection and the second level. A spiked gene was detected
($P^p_g\ge 0.90$ in either part of the primary contrast) in 3 to 28\% of cases with $m=2$, 63 to 90\%
with $m=4$ and 93 to 100\% with $m=6$, across arms and sets. Detection came almost entirely from the
Bernoulli part. A spike mostly turns non-carriers into carriers with the weight of a typical variant, which
leaves the scores among carriers unchanged: the Gamma part detected 0 to 30\% of the spiked genes, at most one
of 40 in the de novo arm and most in the high-weight de novo and the recessive arms. The spikes also increased the
number of candidates among the genes without a spike, which the permutation-based false discovery rate, computed
from the null of the real data, does not count. They were genes close to the threshold in the real data (at least
three quarters of them with posterior probabilities between 0.79 and 0.90): the spikes moved the probabilities of
the genes without a spike away from 0.5, slightly upwards above it and more strongly downwards below it, so that, in the Bernoulli part, the
genes in the control-excess direction ($P\le 0.10$) rose from 3 to between 11 and 29 per data set in HF and from 5 to between 17 and 26 in PF (real lists in
Table~\ref{tab:lists}), whereas the share of spiked neighbours in the network had a negligible effect. For
$m\ge 4$ the estimate for the Bernoulli candidate list was 0.01, below the realised proportion of false candidates.
That proportion can only be bounded, since some candidates of the real data may be true: it was 0.07 to 0.21 if
they are true and 0.17 to 0.25 if they are false. For the Gamma part the estimate was 0.61 to 1.16, above the
realised proportion (0.05 to 0.80 across the two bounds): the Gamma candidate list remained at the level of its
null in every configuration.

The two-level rule behaved as expected (Table~\ref{tab:sim_arms}) in the de novo, recessive and cohort-level arms.
Among detected genes, level 2 was reached through transmissions by 50 to 90\% of the recessive genes and through
candidate de novo events by 75 to 100\% of the de novo genes (the lower value from four detected genes), whereas only
0 to 32\% of the cohort-level genes reached it by any route. In the technical arm it did not: it passed 75 to 100\%
of the genes, through their spurious de novo events: the de novo route does not distinguish a random
technical artefact from a true de novo variant, and every de novo event in a candidate gene requires confirmation by
an independent technique. The excess of probands over parents (route (a)) was rarely the operative route with
separate proband groups (0 to 41\%) and more often with pooled probands. The negative-control contrast, parents
against controls, flagged 78 to 100\% of the detected cohort-level genes but also 54 to 70\% of the detected
genes of the de novo arms with separate proband groups ($m=4$ or 6 in both cases), so it is not specific and is
reported, not used as a filter. Among the genes without a spike, the two-level list had a realised false discovery
proportion between 0.02 and 0.14 for $m=4$ and 6. With the ICAR form in the Bernoulli part and the independent form in the Gamma part, detection was similar and the realised false discovery proportion of the two-level list slightly higher
(0.05 to 0.18).

An additional arm placed the signal in the score among carriers, at an unchanged carrier frequency. In each target
gene, one third, two thirds or all of the proband carriers of \GI\ and of \GII\ received an additional variant with a
weight from the upper quartile, inherited from a carrier parent when the parents are sequenced (four target genes per
data set, 10 replicates per share); a share replaces a fixed number of probands since only 34 genes have at
least two eligible carriers in each proband group. The Gamma part detected 35 to 43\% of the spiked genes with one third,
68\% with two thirds and 53\% with all carriers, and the Bernoulli part none. Detection depended on the number of control
carriers, against which the scores among carriers are compared: it was 80 to 83\% for target genes with at least six
control carriers (two thirds and all carriers), and the target genes of the largest share had fewer such carriers. The Gamma candidate list
remained at the level of its null (estimated false discovery rate 0.42 to 0.83), and 5 to 14\% of the detected genes
reached level 2, almost all through transmissions; the parents who transmit the added variant carry it too, so the
negative-control contrast flagged 47 to 100\% of the detected genes.

\subsection{Comparison with standard tests}\label{sec:sim_standard}

\begin{figure}
\centering
\includegraphics[width=\textwidth]{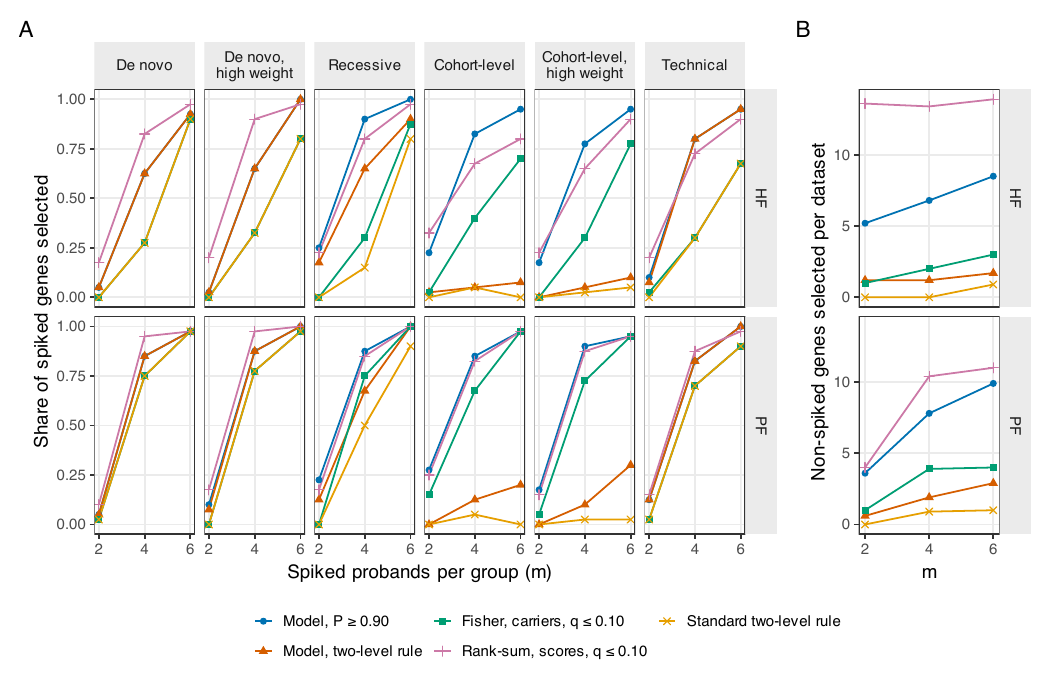}
\caption{Semi-synthetic simulation. (A) Share of the spiked genes selected, by arm, effect $m$ and set (HF:
separate proband groups; PF: pooled probands), for the model (candidates with $P\ge 0.90$; two-level rule) and for
standard tests at their usual thresholds (Fisher test of carrier status and rank-sum test of the score at BH $q\le
0.10$; standard two-level rule with the Fisher test at $q\le 0.10$ at level 1). (B) Genes without a spike selected
per data set. The comparison at matched level-1 size is in Section~\ref{supp:standard} of the Supplement.}\label{fig:simulation}
\end{figure}

On the same data sets we applied a one-sided Fisher test of carrier
status and a one-sided rank-sum test of the score, cases against the controls, and a standard two-level rule
built from such tests: level 1 by the Fisher test, level 2 by a one-sided Fisher test of carrier status of the
probands against the parents ($p<0.05$), the transmission test or a candidate de novo event (Section~\ref{supp:standard} of the
Supplement). Without a threshold, neither method discriminated the spiked genes better than the other overall. The
areas under the curve differed by at most 0.04 for $m\ge 4$. For $m=2$ the model was lower in the de novo arms (0.75
to 0.87 against 0.92 to 0.96) and, with pooled probands, by at most 0.06 in the other arms, and higher in the
recessive and cohort-level arms with separate proband groups (0.87 to 0.94 against 0.82 to 0.92). Among the ten top-ranked
genes, the model recovered at least as many spiked genes as either test in 18 of the 24 configurations of the
recessive, cohort-level and technical arms, but fewer than the better of the two tests in all 12 configurations of
the de novo arms. At their usual thresholds the two methods are not comparable (Figure~\ref{fig:simulation}): the
model's level 1 ($P\ge 0.90$) selected 3.6 to 9.9 genes without a spike per data set, the Fisher test at BH $q\le
0.10$ 1.0 to 4.0 and the rank-sum test 13.4 to 13.9 in HF and 4.0 to 11.0 in PF; with the Fisher list cut to the
size of the model's list, it selected as many genes without a spike (3.9 to 9.8). With the level-1 lists of the two
methods matched in size in every data set (1 to 37 genes), the sensitivity of the two-level rules depended on the
arm. In the recessive arm with $m=4$ and separate proband groups it was 0.65 for the model's rule, 0.65 with the
model at level 1 and the standard support, 0.50 with the Fisher test at level 1 and the model's support, and 0.50
for the standard rule; in the de novo arms the Fisher test at level 1 was more sensitive (0.75 against 0.63 with
$m=4$). With $m=6$, the model's rule passed 8 to 30\% of the cohort-level genes, against 0 to 5\% when its route (a)
was replaced by the Fisher test of probands against parents. A standard rule with level 1 at $p<0.05$ selected 0.9
to 2.0 genes without a spike per data set, against 0.6 to 2.9 for the model's rule. In the simulation, therefore,
the two rules have comparable operating characteristics at the same list size; the model is more sensitive to
inherited signals and less specific through route (a)
(Section~\ref{supp:standard} of the Supplement).

\section{Application to paediatric cholestasis}\label{sec:application}

\subsection{Analysis sets}\label{sec:sets}

Table~\ref{tab:sets} lists the analysis sets. The primary analysis uses the \texttt{h\_af05} score in the set
with separate proband groups (HF) and in the set with pooled probands (PF), both against the NYGC controls. The
other score versions, the strict \GI, the cardiology controls, the callable mask, the twin scores restricted to
variants present in gnomAD and the phase 3 exomes as controls are sensitivity analyses, fitted with the primary
model.

\begin{table}
\caption{Analysis sets of the cholestasis application. All sets include the 40 parents (\GIII) and the 2025-run
terms. In parentheses, the number of individuals in each group; $n$, the number of individuals in the set, parents
included; Genes, the number of genes analysed in the set, since genes with no carrier of \texttt{h\_af05} among its
individuals are removed (Section~\ref{sec:scores}).}\label{tab:sets}
\begin{tabular}{@{}lllrr@{}}
\toprule
Set & Probands & Controls & $n$ & Genes \\
\midrule
HF (primary, separate probands) & \GI\ (25), \GII\ (24) & \GIVa\ (103) & 192 & 498 \\
PF (primary, pooled probands) & \GXII\ (49) & \GIVa\ (103) & 192 & 498 \\
\addlinespace
Strict \GI & \GI\ (15), \GII\ (24) & \GIVa\ (103) & 182 & 494 \\
Cardiology controls & \GI\ (25), \GII\ (24) & \GIVb\ (58) & 147 & 486 \\
Callable mask, separate probands & as HF & \GIVa\ (103) & 192 & 484 \\
Callable mask, pooled probands & as PF & \GIVa\ (103) & 192 & 484 \\
Phase 3 exomes as controls & as HF & \GIVa\ (104), phase 3 & 193 & 515 \\
\bottomrule
\end{tabular}
\end{table}

\subsection{Descriptive summaries}\label{sec:descriptive}

Per individual and over the 498 genes, the medians in \GI, \GII, \GIII\ and \GIVa\ were, respectively, 6.21, 6.54,
6.39 and 5.49 for the total \texttt{h\_af05} score, 19, 20, 19 and 18 for the number of genes with a positive score,
and 10, 12, 11 and 10 for the number of synonymous variants under the same frequency rule. About 96\% of the
individual--gene pairs have a zero score in every group, and the mean positive score is 0.31 to 0.33.

\begin{table}
\caption{Per-individual totals over the 621 genes of the panel, mean by group: hypomorphic score \texttt{h\_af05}
with all variants and split by presence in gnomAD, and number of synonymous variants under the same frequency
rule. \GIVb\ was called with a different pipeline, and absence from gnomAD is not comparable between the in-house and the
public call sets (Section~\ref{sec:scores}).}\label{tab:totals}
\begin{tabular}{@{}lrrrrrr@{}}
\toprule
& & \multicolumn{3}{c}{\texttt{h\_af05}} & \multicolumn{2}{c}{Synonymous} \\
\cmidrule(lr){3-5}\cmidrule(l){6-7}
Group & $n$ & All & Not in gnomAD & In gnomAD & All & Not in gnomAD \\
\midrule
\GI & 25 & 6.32 & 0.73 & 5.59 & 10.40 & 0.64 \\
\GII & 24 & 6.36 & 0.82 & 5.54 & 11.92 & 0.63 \\
Probands (\GXII) & 49 & 6.34 & 0.78 & 5.57 & 11.14 & 0.63 \\
Parents (\GIII) & 40 & 6.37 & 0.63 & 5.73 & 11.83 & 0.25 \\
\GIVa & 103 & 5.60 & 0.06 & 5.54 & 11.09 & 0.00 \\
\GIVb & 58 & 6.53 & 1.70 & 4.84 & 11.62 & 0.28 \\
\bottomrule
\end{tabular}
\end{table}

\begin{figure}
\centering
\includegraphics[width=0.85\textwidth]{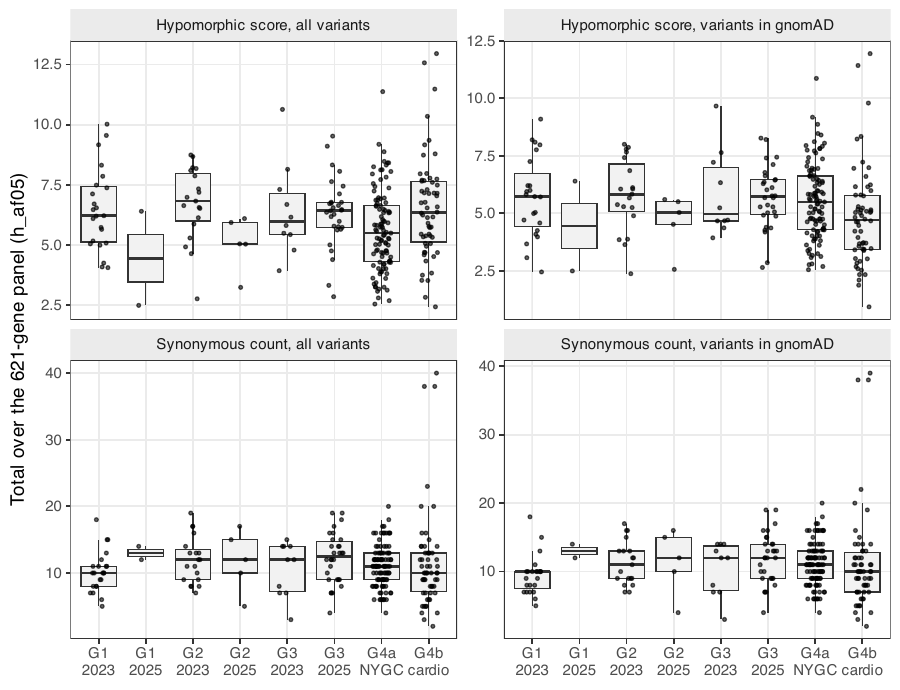}
\caption{Per-individual totals over the 621-gene panel of the hypomorphic score \texttt{h\_af05} and of the
synonymous count under the same frequency rule, with all variants and with the variants present in gnomAD only, by
group and call-set series: in-house groups by sequencing run, since the two runs differ in provider and capture
design (Section~\ref{sec:calling}); \GIVa: NYGC calls; \GIVb: cardiology controls.}\label{fig:qc_totals}
\end{figure}

Table~\ref{tab:totals} gives the mean totals per individual over the 621 genes of the panel, and
Figure~\ref{fig:qc_totals} their distributions by call-set series. The probands and the parents exceeded \GIVa\ in
total \texttt{h\_af05} by the same amount, about 0.75 per individual (two-sided rank-sum $p=0.008$ and 0.007), and the
excess lies in the variants absent from gnomAD ($p<10^{-14}$ in both comparisons): the totals restricted to variants
present in gnomAD did not differ ($p=0.80$ and 0.45). The cardiology controls, called with a different pipeline, had
the largest total of absent variants and the smallest of present ones. The true variants of the 1000 Genomes
individuals are part of gnomAD by construction, so absence from gnomAD is not comparable between the in-house and the
public call sets (Section~\ref{sec:scores}). The synonymous counts did not differ in total ($p=0.92$ and 0.16), but
their variants absent from gnomAD were also confined to the in-house call sets ($p<10^{-13}$ and $<10^{-6}$). This
model-free difference between the recruited cohort and \GIVa, shared by probands and parents, is the background
against which the case--control contrasts below should be read.

\subsection{Model fit and comparison}\label{sec:fit}

Every retained fit passed all posterior predictive checks. A Tweedie likelihood, in which a single predictor
determines both the probability of a zero score and the mean of the positive scores, had a WAIC larger by more than
2000 units than the hurdle model (Section~\ref{supp:tweedie} of the Supplement). The structures of the deviations were compared with
the ICAR common field in both parts. In HF, the independent deviations had a higher log
marginal likelihood than the copied deviations (difference 6.0; $-13325.9$ against $-13331.9$), a lower WAIC
(difference 14.0; 25679.7 against 25693.7) and a higher expected log predictive density of the zero/non-zero outcome
(difference 8.1, standard error 5.2). Although the copy coefficients were positive (posterior means
0.76 to 1.03), the copy model was poorly calibrated, with empirical false discovery rates of the
case-excess selection of 0.77 (HF) and 0.69 (PF) against 0.15 and 0.11 for the independent
model. ICAR deviations lowered the log marginal likelihood by 59 (HF) and 47 (PF) units and raised WAIC by
40 and 28. Separate deviation precisions for seed and network genes lowered the log marginal likelihood
by 11 (HF) and 8 (PF) units, and a third precision for the diagnostic genes by 17 to 21 units. The only gene they
added to a case-excess list was the seed gene \gene{STXBP2}, in the Gamma part in HF ($P=0.94$ and 0.90 with two and
three precisions, against 0.88 with a single precision); the third precision shortened mainly the Gamma-part lists (in PF
the case-excess list from four genes to one).

Table~\ref{tab:field} compares the forms of the common field. The BYM2 form had the lowest WAIC in both sets, 8.1
(HF) and 4.1 (PF) units below the independent form (standard errors 5.9 and 5.8), and the ICAR form the highest,
48.2 and 54.5 units above it (standard errors 23.8 and 24.3). Split by part, the BYM2 form improved on the
independent form in the Bernoulli part by about one standard error (5.9 and 4.9 units, standard errors 5.6 and 5.5)
and was equivalent to it in the Gamma part, whereas the ICAR form was worse than the independent form by about one
standard error in the Bernoulli part (12.7 and 16.3 units) and by two in the Gamma part (35.5 and 38.2 units); the
ICAR form in the Bernoulli part alone, with the independent form in the Gamma part, did not change this ranking. The
BYM2 mixing parameter locates the contribution of the network: its posterior mean was 0.16 (95\% interval
0.06 to 0.30) in the Bernoulli part and 0.02 (0.001 to 0.07) in the Gamma part in HF, and 0.15 (0.06 to 0.30) and 0.02
(0.001 to 0.09) in PF. Beyond the covariates, the network therefore accounts for about a sixth of the variance of the
common field of carrier status, an interval that excludes values near zero, and for none of that of the scores among
carriers. The criterion for a network claim (Section~\ref{sec:checking}) is not met, since no structured form
improves WAIC over the independent form by two standard errors and the Bernoulli-part mixing parameter is well
below 0.5. We use the BYM2 form in both parts as the primary model of the application and of the simulation
(Section~\ref{sec:simulation}): it estimates the share of the network instead of imposing or excluding it, and its
predictive fit is comparable to that of the independent form. The WAIC of its three runs ranged over 12.8 (HF) and
3.3 (PF) units, about the size of its difference from the independent form. The runs agreed within 1.3 (HF) and 0.4
(PF) units of log marginal likelihood, and every predictive check passed. In HF the case-excess candidates of the primary model were candidates under every
form of the field; \gene{JUP} reached 0.90 in the Bernoulli part only with the ICAR form in that part (0.905 and
0.900, against 0.884 under the primary model).

\begin{table}
\caption{Forms of the common gene field with \texttt{h\_af05}: WAIC of the retained run (largest marginal likelihood of three); $\Delta$ Bernoulli and
$\Delta$ Gamma, WAIC difference from the independent form in each part (standard error of the pointwise
differences), negative values favouring the form; $\varphi^\B$, $\varphi^\G$, posterior mean of the BYM2 mixing
parameter in the Bernoulli and Gamma parts (Section~\ref{sec:priors}), the share of the field's variance that
follows the network. BYM2: the primary model. ICAR / independent: ICAR form in the Bernoulli part and independent
form in the Gamma part.}\label{tab:field}
\begin{tabular}{@{}llrrrc@{}}
\toprule
Set & Common field & WAIC & $\Delta$ Bernoulli & $\Delta$ Gamma & $\varphi^\B$, $\varphi^\G$ \\
\midrule
HF & independent & 25631.5 & 0 & 0 & \\
   & ICAR        & 25679.7 & $+12.7$ (16.5) & $+35.5$ (17.1) & \\
   & BYM2        & 25623.5 & $-5.9$ (5.6) & $-2.1$ (1.9) & 0.16, 0.02 \\
   & ICAR / independent & 25643.3 & $+13.1$ (16.6) & $-1.3$ (0.4) & \\
\addlinespace
PF & independent & 25637.2 & 0 & 0 & \\
   & ICAR        & 25691.7 & $+16.3$ (16.6) & $+38.2$ (17.8) & \\
   & BYM2        & 25633.1 & $-4.9$ (5.5) & $+0.8$ (1.7) & 0.15, 0.02 \\
   & ICAR / independent & 25653.5 & $+17.6$ (16.7) & $-1.3$ (1.2) & \\
\bottomrule
\end{tabular}
\end{table}

Under the primary model, in HF, the posterior median standard deviation of the \GIVa\ deviations was 0.32 in the
Bernoulli part (95\% interval 0.22 to 0.44), larger than that of \GI\ (0.13, interval 0.02 to 0.40), and 0.22 in
the Gamma part (0.13 to 0.34), similar to that of \GI\ (0.22). Those of \GII\ and \GIII\ were 0.05 to 0.08, so that
their deviations are shrunk almost to zero; the deviations of the 2025 run had standard deviation 0.18 in the
Bernoulli part. In the label-permutation fits the \GIVa\ deviations of the Bernoulli part had a smaller spread:
computed from the posterior mean of the precision, their standard deviation was 0.31 in the real fit of both sets,
above the 95th percentile of the 100 permuted fits (0.26). The standard deviation of the common field was 0.63 in the Bernoulli part and 0.56 in the Gamma part, and the
Gamma shape was 1.65 (1.57 to 1.73). The PF values were nearly identical.
Section~\ref{supp:checks} of the Supplement gives the posterior summaries of all hyperparameters and fixed effects.

\subsection{Case--control and within-cohort contrasts}\label{sec:results}

\paragraph{Within the cohort} Table~\ref{tab:lists} gives the candidate lists of every contrast with their
permutation null means. No gene was a candidate in any contrast among in-house groups, in either part or
direction. Taken alone, the comparisons within the cohort therefore produced no more candidates than chance, and none of the case--control candidates below was reproduced by
them; the strong shrinkage of the \GII\ and \GIII\ deviations (Section~\ref{sec:fit}) limits their power.

\begin{table}
\caption{Candidate lists of the primary sets: number of genes with an excess in the second group of the contrast
($P^p_g\ge 0.90$) and in the first ($P^p_g\le 0.10$), by part, and in parentheses its mean under the permutation
null (main scheme for the contrasts with the controls, cases scheme within the cohort); the ratio of the mean to the
number is the list false discovery rate (Section~\ref{sec:selection}). In each contrast the first group is the one
expected to carry less burden (Section~\ref{sec:contrasts}), so that the excess in the second group is, for
example, the excess in the probands over the controls.}\label{tab:lists}
\begin{tabular}{@{}llcccc@{}}
\toprule
& & \multicolumn{2}{c}{Bernoulli} & \multicolumn{2}{c}{Gamma} \\
\cmidrule(lr){3-4}\cmidrule(l){5-6}
Set & Contrast (first against second) & Excess in second & Excess in first & Excess in second & Excess in first \\
\midrule
HF & \GIVa\ against \GI & 2 (0.31) & 3 (0.35) & 3 (3.71) & 2 (1.92) \\
   & \GIVa\ against \GII & 1 (0.23) & 5 (0.35) & 0 (2.54) & 3 (1.57) \\
   & \GIVa\ against \GIII & 1 (0.25) & 5 (0.44) & 2 (2.78) & 2 (1.85) \\
   & \GII\ against \GI & 0 (0.38) & 0 (0.21) & 0 (1.90) & 0 (1.85) \\
   & \GIII\ against \GI & 0 (0.45) & 0 (0.21) & 0 (2.12) & 0 (0.97) \\
   & \GIII\ against \GII & 0 (0.25) & 0 (0.19) & 0 (1.83) & 0 (0.92) \\
\addlinespace
PF & \GIVa\ against \GXII & 1 (0.27) & 5 (0.66) & 0 (2.76) & 1 (2.12) \\
   & \GIVa\ against \GIII & 1 (0.29) & 4 (0.62) & 0 (2.41) & 0 (1.80) \\
   & \GIII\ against \GXII & 0 (1.06) & 0 (0.11) & 0 (1.84) & 0 (1.77) \\
\bottomrule
\end{tabular}
\end{table}

\paragraph{Against the external controls} In every contrast with \GIVa, the Bernoulli part had more candidates than
the permutation null mean in both directions, and the longest list was that of the control excess, with list false
discovery rates of 0.07 to 0.16. In HF, \GIVa\ against \GI, the case-excess candidates were \gene{ASAH1} and
\gene{DCDC2}, with a rate of 0.16 (6\% of the permutations had as many); the selection rule retained \gene{ASAH1} (list false discovery rate 0.04) and the control-excess gene
\gene{IL11RA} (0.02). In PF the case-excess list was \gene{ASAH1} alone, with a
rate of 0.27. The Gamma part had three case-excess candidates in HF (\gene{ATP7B}, \gene{PKHD1}, \gene{MED24}) and
none in PF, no more than its null means (3.71 and 2.76), as anticipated by the simulation; the selection rule
retained \gene{ATP7B} in this part, at the level of its permutation null. The lists near the threshold depend on the
form of the field. With the ICAR form in the Bernoulli part, \gene{JUP} was also a case-excess candidate in HF
($P=0.905$ with the ICAR form in both parts, 0.900 with the ICAR form in the Bernoulli part only, against 0.884 in
the primary model) and \gene{DCDC2} in PF (0.913 and 0.927, against 0.883), and the HF control-excess list had 12
genes instead of 3. With the ICAR form in the Gamma part, \gene{PIEZO1}, \gene{RANBP10} and \gene{IARS1} were also
Gamma candidates in HF ($P=0.902$, 0.902 and 0.909, against 0.889, 0.869 and 0.843), and \gene{ATP7B},
\gene{MED24}, \gene{PKHD1} and \gene{GYS2} in PF (0.957, 0.951, 0.939 and 0.903, against 0.864 to 0.869 and
0.833), and \gene{RPS3}, which has no \GII\ carrier, against \GII\ (0.615 in the primary model). Such changes are
expected from Gamma-part lists at the level of their null.

\paragraph{Parents against the same controls} Over genes, the posterior probabilities of \GIVa\ against \GI\ and
of \GIVa\ against \GIII\ had Spearman correlation 0.96 in the Bernoulli and 0.89 in the Gamma part (1.00 and 0.97
in PF), and every candidate reappeared with a similar probability in the parents: \gene{ASAH1} 0.962 against
0.913, \gene{DCDC2} 0.904 against 0.879, and in the Gamma part \gene{ATP7B} 0.952 against 0.912, \gene{PKHD1}
0.946 against 0.914 and \gene{MED24} 0.925 against 0.884. This agreement is largely a property of the model, not of
the data: under 100 permutations of the main scheme the same correlations had medians 0.85 (range 0.41 to 0.99)
and 0.89 (0.43 to 0.99) in HF, and 0.96 and 0.98 in PF. Both contrasts share the deviation of \GIVa. Since the deviations of the parents are shrunk almost to zero, and
those of \GI\ much more than those of \GIVa\ in the Bernoulli part (Section~\ref{sec:fit}), this deviation dominates
the contrast of the parents in both parts and that of \GI\ in the Bernoulli part. The one-sided Fisher and rank-sum
tests of the same two contrasts had Spearman correlations of only 0.19 and 0.11 in HF (0.42 and 0.33 in PF). Like
the probands, the parents against the controls had more Bernoulli candidates than the permutation null in both
directions (Table~\ref{tab:lists}), and in HF their case-excess candidates (\gene{ASAH1} in the Bernoulli part,
\gene{ATP7B} and \gene{PKHD1} in the Gamma part) were candidates of \GI\ as well; this excess
over the permutation null, which exchanges the labels of all groups, shows that \GIVa\ differs
from the in-house individuals, but it is not a separate replication in the parents, since the two contrasts share
the deviation of \GIVa. The evidence that the difference is between the recruited cohort and the TSI controls, and
not specific to the affected children, comes from the model-free totals (Section~\ref{sec:descriptive}) and from
the within-cohort contrasts, whose candidate lists were at the level of their permutation null. Genome-wide ancestry at common variants differed by less than the pre-specified threshold (Section~\ref{sec:qc}), and the difference is not explained by cryptic relatedness
(the mean kinship between in-house individuals of different families was $-0.011$, indicating more heterogeneous
ancestry than the TSI controls, not closer relatedness). The control-excess genes are driven by one or two variants
with gnomAD frequency between 2\% and 5\% carried by up to 10 of the 103 TSI controls and by at most 2 of the 89
in-house individuals, whose frequencies in the cardiology controls resemble the in-house ones (for example 10/103, 1/89 and
1/58 for the leading variant of \gene{IL11RA}). Rare-variant structure that common-variant $F_{\mathrm{ST}}$ does not
reveal \citep{mathieson2012} and technical effects shared by every in-house call set remain possible explanations,
and we cannot separate them with these data.

\subsection{Two-level results}\label{sec:twolevel_results}

Table~\ref{tab:candidates} lists the level-1 genes. Level 1 was reached by 5 genes in HF (\GIVa\ against \GI),
1 in PF (\GIVa\ against \GXII) and 1 in \GIVa\ against \GII, against permutation null means of 4.0, 3.0 and 2.8,
respectively: the level-1 lists alone
are not distinguishable from the null, mainly because of the Gamma part. Within-cohort support was rare: of the 313
genes with at least one informative transmission, only four had family support (\gene{APOB} and \gene{ATP7B} through
over-transmission, \gene{COG6} and \gene{HERC2} through a candidate de novo event), and the whole panel contained 2
qualifying and 3 synonymous candidate de novo events inside the regions of the transmission analysis
(Section~\ref{sec:tdt}). Both candidate de novo events of
\gene{HERC2} in the probands, one inside and one outside these regions, are at variants present in gnomAD (frequencies
1.5\% and 0.34\%) and carried by other in-house individuals, in a gene with many pseudogene copies; they are most
likely a missed parental genotype or a misalignment. The candidate de novo event of \gene{COG6} was not confirmed by
the clinical review (Section~\ref{sec:review}). Both genes with family support through route (c) therefore rest on
technical events, the kind that the simulation showed this route to admit (Section~\ref{sec:sim_results}).

\begin{table}
\caption{Level-1 genes (case excess, $P\ge 0.90$ in either part of a level-1 contrast, Section~\ref{sec:twolevel}) with their within-cohort
evidence. $P$: posterior probability of case excess in the part in which the gene is a candidate (b: Bernoulli,
g: Gamma), in HF (\GIVa\ against \GI), PF (\GIVa\ against \GXII) and \GIVa\ against \GII; $P_w$: probands above
parents, same part, HF; probabilities of at least 0.90 in bold. $T/U$: transmitted and untransmitted qualifying
variants in the 20 families (Section~\ref{sec:tdt}). Level 2: contrasts in which the gene reached it, and route.
Labels (Section~\ref{sec:labels}) from the sensitivity analyses of Section~\ref{sec:sensitivity}; not strict: below
0.80 with the strict definition of \GI; ancestry: in the primary model, the probability falls below 0.80 without the seven founders
outside the range of the TSI controls (Section~\ref{sec:qc}) in a contrast in which the gene is a candidate; every gene of the table is replicated against \GIVb, a label not
shown. Lower block: genes at level 1 only with the ICAR form of the field (in both
parts; \gene{JUP} also with the ICAR form in the Bernoulli part only), with their probabilities in the primary model
and the level 2 and labels of the analysis with the ICAR form in both parts, in which they were
candidates; the ancestry label is from the primary model, and the mask label was not assessed with this form.}\label{tab:candidates}
\begin{tabular}{@{}llcccccl@{}}
\toprule
Gene & Part & HF & PF & vs \GII & $P_w$ & $T/U$ & Level 2 and labels \\
\midrule
\gene{ATP7B}  & g & \textbf{0.952} & 0.864 & 0.890 & 0.69 & 8/0  & HF only (transmission) \\
\gene{PKHD1}  & g & \textbf{0.946} & 0.868 & 0.892 & 0.67 & 13/11 & no; not strict \\
\gene{MED24}  & g & \textbf{0.925} & 0.869 & 0.894 & 0.68 & --   & no; possibly artefactual, mask \\
\gene{DCDC2}  & b & \textbf{0.904} & 0.883 & 0.883 & 0.67 & 3/1  & no; mask \\
\gene{ASAH1}  & b & \textbf{0.962} & \textbf{0.934} & \textbf{0.926} & 0.80 & --   & no; call-set dependent, mask \\
\addlinespace
\gene{JUP}    & b & 0.884 & 0.873 & 0.846 & 0.66 & 2/1  & no; not strict \\
\gene{PIEZO1} & g & 0.889 & 0.727 & 0.518 & 0.88 & 10/13 & HF only (probands above parents); ancestry \\
\gene{IARS1}  & g & 0.843 & 0.755 & 0.748 & 0.67 & 1/2  & no; ancestry \\
\gene{RANBP10}& g & 0.869 & 0.758 & 0.747 & 0.70 & --   & no; possibly artefactual (HF), not strict \\
\gene{GYS2}   & g & 0.836 & 0.833 & 0.882 & 0.58 & 1/1  & no; ancestry \\
\gene{RPS3}   & g & 0.491 & 0.560 & 0.615 & 0.38 & 1/1  & no; no \GII\ carrier \\
\bottomrule
\end{tabular}
\end{table}

\gene{ATP7B} reached level 2 in HF, through its transmissions: in the 20 families, heterozygous
parents transmitted a qualifying \gene{ATP7B} variant to the affected child 8 times and never failed to transmit it
($T=8$ transmitted and $U=0$ untransmitted variants, Section~\ref{sec:tdt}; $p=0.004$), 3 times in families of \GI\ probands and 5 times in families of \GII\ probands. Its
case--control signal lies in the Gamma part ($P=0.952$ in HF, 0.864 in PF and 0.890 against \GII): among carriers,
the variants of the probands have higher predicted effect than those of the controls. Since the PF and \GII\
contrasts fall below 0.90, \gene{ATP7B} reaches level 2 in the contrast with the diagnosed probands only, whereas
with the ICAR field in both parts it reached it in all three ($P=0.973$, 0.957 and 0.946). \gene{PIEZO1} illustrates
the opposite sensitivity: with the ICAR field in both parts, its case--control probability (0.902) reached level 1
and its Gamma-part probands exceeded the parents ($P=0.929$), so that it reached level 2; in the primary model the
two probabilities are 0.889 and 0.884. Its 10 transmissions and 13 non-transmissions give no family support, and
both probabilities fall without the seven founders outside the range of the TSI controls
(Section~\ref{sec:sensitivity}).

Under the transmission-randomisation null (Section~\ref{sec:twolevel}), the expected numbers of level-2 genes in HF, in PF and
in \GIVa\ against \GII\ were 0.33, 0.10 and 0.02, respectively, against 1, 0 and 0 observed genes, so the list false
discovery rate of the HF list is 0.33. At least one gene reached level 2 in 32, 10 and 2 of the 100 replicates of
the three contrasts, respectively. Most of the HF null comes from route (a),
probands above parents, which no observed level-2 gene used: a gene passed through it in 28 replicates, almost always
\gene{PIEZO1}, which misses level 1 by 0.011 in the observed data, and through the family routes (b) and (c) in 5.
With family support only from the affected children outside the
level-1 contrast (the \GII\ families for HF), \gene{ATP7B} remained at level 2, the null mean was 0.33, and a gene
passed through the family routes in 4 of the 100 replicates.

For \gene{ATP7B}, each of the eight informative parental variants can be transmitted or not, which gives $2^8=256$
configurations of the transmissions. Of these, 103 were selected at level 1, and only the observed one has all eight
variants transmitted ($T=8$): the transmission test conditional on selection has $p=1/103=0.010$, against $p=0.004$
unconditionally. The selection favours configurations with many transmissions: 7 of the 8 configurations with $T=7$
and 20 of the 28 with $T=6$ were selected, and none with $T\le 1$. This is the dependence that the conditional test
removes. Five of the eight transmissions occurred in families of \GII\
probands, who do not enter the contrast of \GIVa\ with \GI\ directly; the test on these alone, which does not need
the enumeration, gives $p=0.031$. In the full null, \gene{ATP7B} was selected at level 1 in 47 of the 100 replicates
and never with $T=8$.

Under the first of the two simpler nulls of Section~\ref{sec:twolevel}, which keeps the observed transmissions, the
level-2 null means in HF, in PF and in \GIVa\ against \GII\ were 1.38, 0.75 and 0.56, respectively, all larger than
under the transmission-randomisation null, and \gene{ATP7B} reached level 2 in 73 of the 100 HF permutations, which
shows that this null counts the observed signal. Under the second, with the transmissions redrawn independently of the
selection, they were 0.45, 0.05 and 0.03, the HF null coming mostly through route (a) under the permuted labels (0.40
genes).

Over the panel, qualifying \texttt{h\_af05} variants were transmitted 411 times and
not transmitted 385 times (permutation $p=0.19$), and synonymous variants 212 and 238 times ($p=0.89$). Since each
affected child is compared with the expectation from its parents, this count is a test, immune to population
structure, of a joint contribution of heterozygous hypomorphic variants across the panel, such as an oligogenic model
would predict: the affected children did not receive more qualifying variants than expected. Over the
five case-excess candidates of the primary contrasts, the counts were 24 and 12, of which 8 and 0 in \gene{ATP7B}
(permutation $p=0.031$; weighted $p=0.025$), and the synonymous variants of the same genes were transmitted 3
and not transmitted 7 times ($p=0.92$); over the ten candidates of HF and PF obtained with the ICAR field in both parts the counts were 38 and 29
($p=0.17$; weighted $p=0.066$), and \gene{RPS3}, a candidate against \GII\ only, had 1 and 1. The candidates were selected with the same probands whose
genotypes contain the transmitted alleles, so these $p$-values are not independent of the selection and are
descriptive; the transmission-randomisation null and the conditional test of \gene{ATP7B}
above take the dependence into account. With the
\texttt{h\_rare} version, the only candidate was \gene{ASAH1}, which is not informative in the families; with the
ICAR field in both parts, \gene{ATP7B} was also an \texttt{h\_rare} candidate, and the two genes had 8 transmissions
and none untransmitted, those of \gene{ATP7B} above ($p=0.004$), with balanced synonymous transmissions (1 and 1).

\subsection{Candidate genes and clinical review}\label{sec:review}

We first summarise the known function and disease associations of the candidate genes, and then the review of
their carriers by the clinical geneticists.
\gene{ATP7B} encodes a copper-transporting ATPase of the hepatocyte; biallelic variants cause Wilson disease, an
autosomal recessive accumulation of copper in the liver and the brain \citep{bull1993atp7b,tanzi1993atp7b}. None of
the children who received an \gene{ATP7B} variant carries a second qualifying single-nucleotide variant in the gene;
a second allele outside the scope of the scores (an insertion, a deletion, a copy-number change or a deep intronic
variant) or a modifying role of heterozygous variants are both compatible with the data. Heterozygous carriers of
pathogenic \gene{ATP7B} variants are common, about 1 in 31 individuals in a French population sample, far more than
the prevalence of Wilson disease implies \citep{collet2018atp7b}. \gene{PIEZO1} encodes a
mechanically activated ion channel; gain-of-function variants cause dehydrated hereditary stomatocytosis, a
haemolytic anaemia \citep{albuisson2013piezo1}, and biallelic loss-of-function variants a generalised lymphatic
dysplasia \citep{fotiou2015piezo1}; in mouse cholangiocytes it acts as a mechanosensor that couples cell swelling to
the secretion of ATP \citep{desplat2021piezo1}. It is a large and variable gene, carried by 28\% of the controls and by half of the
parents, and its case--control signal is a difference in ancestry that does not survive the exclusion of the seven
founders outside the range of the TSI controls (Section~\ref{sec:sensitivity}). Among the genes without within-cohort support, \gene{DCDC2} is the most plausible biologically: biallelic
variants cause neonatal sclerosing cholangitis \citep{girard2016dcdc2,grammatikopoulos2016dcdc2}, and none of
the 103 TSI controls carries a qualifying variant. For \gene{MED24}, the third Gamma-part candidate, labelled
possibly artefactual, we know of no established link with liver disease. \gene{JUP}, a candidate only with the ICAR
form of the field, encodes plakoglobin, whose loss causes Naxos disease, a cardiocutaneous syndrome
\citep{mckoy2000jup}; we know of no established link with the liver either. \gene{MED24} and \gene{JUP} entered the
panel through the network expansion, not as seed genes. \gene{PKHD1}, the gene of autosomal recessive polycystic
kidney disease with congenital hepatic fibrosis \citep{ward2002pkhd1}, is among the diagnostic genes of the \GI\
probands; for \gene{ATP7B}, the clinical reports of two \GI\ probands list a single heterozygous variant, without a
diagnosis of Wilson disease. \gene{COG6}, which had family support but did not reach level 1, is the gene of a
congenital disorder of glycosylation in which liver involvement is a core feature \citep{rymen2015cog6}; its family
support rests on a candidate de novo event that the clinical review did not confirm (see below).
\gene{ASAH1} is a technical artefact: its control carrier fraction is 2\% in the NYGC calls and 21\%
in the phase 3 exomes of the same individuals, it has no carrier left under the callable mask, and its probands carry
10 apparent de novo alleles, the pattern reproduced by the technical arm of the simulation; all lie outside the
regions of the transmission analysis, so route (c) did not count them.

The candidate genes and their carriers were reviewed by the clinical
geneticists of the institute, against the variants of the probands and parents in the database of the clinical
reanalysis. No proband had a biallelic genotype in a candidate gene that could explain the disease, and the positive control behaved as expected: the only two probands with
two \gene{ABCB4} variants are the two with a diagnosis of progressive familial intrahepatic cholestasis type 3. The
two \gene{PKHD1} variants in trans in one \GII\ proband include a missense variant with a \texttt{MAX\_AF} of 4.8\%,
carried by 8 of the 40 parents and by 14 of the 103 controls, which cannot form a plausible recessive genotype, an
example of the scope of the 5\% cap (Section~\ref{sec:scores}). The candidate de novo event of \gene{COG6}, a
splice-region variant called in the proband from 2 of 11 reads, was not confirmed by the geneticists on inspection of
the proband's sequence data, and is a false call. In November and December 2026, after the groups had
been defined, the case-level reanalysis gave a molecular diagnosis to three \GII\ probands: homozygous in \gene{TULP3},
a ciliary gene of progressive liver, kidney and heart disease \citep{devane2022tulp3} that is not in the panel;
compound heterozygous in \gene{AKR1D1}, a gene of a defect of bile acid synthesis with neonatal cholestasis
\citep{seki2013akr1d1}; and in \gene{HNF1B}, a gene of renal cysts and diabetes whose phenotype can include neonatal
cholestasis \citep{kotalova2015hnf1b}. Both genes are in the panel. Sanger confirmation of the \gene{TULP3} and \gene{AKR1D1} genotypes is under
way. The groups and the analyses were not changed. Two of these probands received
an \gene{ATP7B} variant from a parent, so that four of the eight \gene{ATP7B} transmissions are to children with a
molecular diagnosis in another gene, these two and the two affected siblings, who share the transmitted variant. Counting the siblings once, as a
test of association requires \citep{martin1997tdt}, gives $T=7$, $U=0$ ($p=0.008$); with
the updated groups, the five transmissions in \GII\ families of the check in Section~\ref{sec:twolevel_results} would
become three ($p=0.125$). Together with the frequency of heterozygous carriers in the population, the review places
\gene{ATP7B} closer to population background or a modifying role than to a cause of the disease in these children.

\gene{ABCB4}, diagnostic in several \GI\ probands, has carriers among 24\% of \GI,
against 4\% of \GII, 5\% of \GIII\ and 4\% of the controls. In HF its contrasts against \GI\ had $P=0.78$, 0.76 and
0.84 in the Bernoulli part (\GII, \GIII\ and \GIVa) and 0.71, 0.72 and 0.51 in the Gamma part: all six above 0.5, as
specified, although the last indicates no difference, and none reaching the candidate threshold. With an excess of
about five carriers in \GI\ only, the model points in the right direction but cannot single the gene out; in the
simulation, by contrast, the spiked carriers were added to both proband groups. The standard rule selects it
(Section~\ref{sec:standard_real}).

\subsection{Comparison with standard tests}\label{sec:standard_real}

Applied to the real data, the one-sided Fisher test of carrier
status at BH $q\le 0.10$ selected only \gene{ASAH1}, the call-set artefact, in HF and PF; the one-sided rank-sum test
of the score selected 14 genes in HF and 4 in PF, \gene{ATP7B} not among them, at a rate that in the simulation
consisted mostly of genes without a spike (13.4 to 13.9 per data set in HF). The standard two-level rule, with level 1 at
Fisher $p<0.05$, had 15 genes at level 1 in HF and two at level 2, \gene{ABCB4} (6 of 25 \GI\ carriers against 2 of 40
parents and 4 of 103 controls) and \gene{PLEKHA4}, both through the route of probands above parents; under the
transmission-randomisation null it was expected to select 2.11 genes (list false discovery rate 1.06). Against \GII\
and in PF it selected \gene{PRSS1}, against null means of 1.33 and 1.22, again through the parents. With level 1 at
$q\le 0.10$, no gene reached level 2. \gene{ATP7B} is not selected by a carrier test: 4 of the 25 \GI\ probands carry a
qualifying variant, against 9 of the 103 controls ($p=0.23$); its signal in the model lies in the Gamma part, the
predicted effect of the variants among carriers. On these data the standard rule therefore finds the positive
control, inside a list that cannot be distinguished from chance, and misses the one gene whose family evidence
passes the conditional test; the model finds the latter and places the positive control at $P$ between 0.76 and 0.84 in the Bernoulli part without selecting it. Details are in Section~\ref{supp:standard} of the Supplement.

\subsection{Sensitivity analyses}\label{sec:sensitivity}

\paragraph{Callable mask} With the scores restricted to the callable mask, \gene{ASAH1} lost all its carriers,
\gene{DCDC2} fell from 0.904 to 0.880, and the case-excess Bernoulli list shrank from 2
genes to none in HF and from 1 to none in PF; the mask removes about half of the scored territory, so part of the
loss is power. The control-excess genes persisted (\gene{IL11RA}, with a probability of control excess of 0.968 in HF and 0.966 in PF, was retained by the
selection rule with and without the mask). In the Gamma part of HF, \gene{ATP7B} (0.928) and \gene{PKHD1} (0.915)
remained above 0.90 and \gene{MED24} fell to 0.878, a list at the level of its null (2 genes against a null mean
of 3.9).

\paragraph{Control series and twin scores} With the phase 3 exomes as controls, \gene{ASAH1} fell to 0.206,
whereas \gene{ATP7B} (0.915), \gene{PKHD1} (0.907), \gene{DCDC2} (0.891) and \gene{MED24} (0.888) kept
probabilities near or above 0.90. With the twin scores restricted to variants present in gnomAD, every level-1 gene
other than \gene{MED24} had a probability of at least 0.87 in HF and PF; \gene{MED24} fell to 0.68 in HF (0.83 in
PF), and among the genes of the lower block of Table~\ref{tab:candidates}, \gene{RANBP10} fell to 0.55. Against the
cardiology controls, every level-1 gene had a contrast of the same sign ($P$ from 0.56 to 0.98), and so did the genes
of the lower block, in the contrasts in which they were candidates.

\paragraph{Frequency versions} With \texttt{h\_rare}, the only candidate was \gene{ASAH1} in PF (Bernoulli part,
0.927), the call-set artefact; \gene{ATP7B} had a Gamma-part probability of 0.826 in HF (0.895
under the mask), whereas with the ICAR field in both parts it was an \texttt{h\_rare} candidate (0.924). With
\texttt{h\_all}, 10 genes were case-excess candidates in the Bernoulli part of HF, and under
the callable mask 6 genes in HF and 7 in PF, with list false discovery rates of 0.065 and 0.070, including genes with
established roles in liver disease. None reached level 2: the probands did not exceed the parents ($P$ between 0.43
and 0.77), and the parents exceeded the controls as much as the probands did (0.91 to 1.00). Of the eight genes in
the two masked lists, five have no carrier excess in the probands with \texttt{h\_af05}, so their signal comes from
common variants, and two have rare qualifying variants carried equally by probands and parents. The eighth,
\gene{KRT18}, has rare qualifying variants in 3 of the 49 probands and in no parent or control, but two of the three
alleles appear as candidate de novo events outside the callable mask, although they are present in gnomAD, and the gene has many
processed pseudogenes (copies of its transcript elsewhere in the genome, whose reads can be aligned to the gene), so
misalignment is the likely explanation. This is the cohort
difference of Section~\ref{sec:results} at common variants; the uncapped score is not reported as evidence of
association. The clinical review (Section~\ref{sec:review}) found no diagnostic genotype in the genes of these lists
with established roles in liver disease: no proband carried the Z allele of \gene{SERPINA1}, which in homozygosity
causes liver disease in a share of infants \citep{sveger1976a1at}, and the only \gene{JAG1} variant, in the gene of
dominant Alagille syndrome \citep{li1997jag1}, was judged almost certainly benign.

\paragraph{Strict \GI} With the 15 probands of the strict definition of \GI, the contrast of \GIVa\ with \GI\ had
no case-excess Bernoulli candidate (\gene{ASAH1} 0.891, \gene{DCDC2} 0.885; permutation null mean 0.36) and one
Gamma-part candidate, \gene{PIEZO1} (0.906; null mean 1.97). \gene{ATP7B} kept a probability of 0.839 and
\gene{MED24} of 0.861, whereas \gene{PKHD1} (0.687) fell below 0.80 and is labelled not strict. In the
within-cohort contrasts of this set, \gene{PIEZO1} was the only candidate, for the excess of the strict \GI\ over
\GII\ and over the parents (0.904 and 0.919), at the level of the permutation null of these contrasts (means 0.87
and 1.02); with the strict definition, \gene{PIEZO1} would therefore reach level 2 through route (a).

\paragraph{Ancestry and affected siblings} Without the seven founders outside the range of the TSI controls
(Section~\ref{sec:qc}), \gene{ATP7B} (0.942), \gene{DCDC2} (0.923) and \gene{ASAH1} (0.962) kept their probabilities in HF, whereas \gene{MED24} fell just below 0.90 (0.895) and \gene{PKHD1} to 0.842. In the lower block of
Table~\ref{tab:candidates}, \gene{IARS1} (from 0.843 to 0.615 in HF) and \gene{GYS2} (from 0.882 to 0.740 against
\GII) also fell below 0.80. The
Gamma-part probability of \gene{PIEZO1} fell from 0.889 to 0.465 (from 0.727 to 0.344 in PF), and that of its
probands above the parents from 0.884 to 0.570. Four of the seven are \GI\ probands without sequenced parents, who enter the
comparison of \GI\ with the parents while their own parents do not. The signal of \gene{PIEZO1}, which also fell
to 0.341 with the phase 3 exomes as controls and to 0.581 with \texttt{h\_rare}, is therefore a difference in
ancestry carried by the less rare qualifying variants, not evidence of association with the disease. It reaches
level 2, with the strict definition of \GI\ and with the ICAR field in both parts, only through route (a), which compares the probands with the parents and is exposed to this composition of the groups. It is also the gene
that reached level 2 most often under the transmission-randomisation null (29 of the 100 replicates). With one affected
child per family (one of the two affected siblings of the quartet removed), the level-1 genes kept probabilities
between 0.86 and 0.94 in HF, and the transmission test of \gene{ATP7B} conditional on the selection, on the seven
transmissions that remain, gave $p=1/32=0.031$.

\paragraph{Genes of the clinical reports} The variants reported in the clinical reports define \GI, and some of
them lie in panel genes, so the scores of these genes partly define the group whose excess is tested. With the genes
of each \GI\ proband's clinical report left out of that proband's data (18 gene--proband cells, 13 of them with a
positive score, among which 2 of the 4 \GI\ carriers of \gene{ATP7B}), the Bernoulli candidates of HF were
\gene{ASAH1} (0.946) and \gene{DCDC2} (0.900); in the Gamma part, \gene{ATP7B} (0.905) and \gene{MED24} (0.900)
were at the threshold and \gene{PKHD1} fell to 0.887, a list of 2 genes against a null mean of 3.1. One of the
eight transmissions of \gene{ATP7B} is to a \GI\ proband whose report lists the gene; without it, seven
transmissions and no untransmitted variant remain (unconditional $p=1/128=0.008$). Refits of the same masked data
gave \gene{ATP7B} probabilities between 0.897 and 0.905, a spread of the order of the Monte Carlo error of a
probability estimated from 1000 posterior samples (about 0.01 at 0.90). Selection at level 1 is therefore decided
by sampling noise in this analysis, and the test conditional on the selection is not defined: in one enumeration the
observed configuration was not selected, in the other it was the only one of the 22 selected configurations with
seven transmissions ($p=0.045$).

\subsection{Network}\label{sec:network_results}

The network had a limited role in the analysis. In the Bernoulli part, the BYM2 field, with about a sixth of the
variance of the common field structured on the network, predicted carrier status about as well as the independent
form, with a WAIC lower by about one standard error; the candidates of the primary model reach 0.90 with the
independent field as well, and the genes of the lower block of Table~\ref{tab:candidates} reach it only with the
ICAR form (Section~\ref{sec:results}). In the contrasts themselves, the statistics below
detected no network structure, which does not exclude a structure too weak to be detected in a cohort of this size.
The posterior mean of the global Moran statistic of the Bernoulli-part \texttt{h\_af05} contrasts ranged from $-0.005$ to $-0.001$,
and the smallest $p$-value of the 18 permutation tests was 0.23, for the cardiology controls against the parents
(the contrasts among in-house groups of the cardiology-control set have no permutations of the cases scheme).
With the \texttt{h\_rare} and \texttt{h\_all} versions under the primary model, the posterior mean of the global Moran
statistic ranged from $-0.005$ to $-0.001$ in HF and PF, with permutation $p$-values of the main scheme between 0.39 and 0.98. The local Moran statistic placed no gene in a
cluster with probability 0.90 or more, in any contrast of the three versions (largest probability 0.855). The
candidate sets did not have more network edges than random sets
of the same size and degree: 1 of 79 configurations had $p\le 0.05$, fewer than expected by chance, none among the
primary contrasts. Two-hit events (two qualifying variants, or one homozygous, in the same gene and proband) outside the
diagnostic genes occurred in at least three probands in five genes with \texttt{h\_af05} and three with \texttt{h\_rare}, below the
threshold of ten for modelling them, and were not modelled. Among the two-hit events of single probands,
which were tabulated but not reported, a compound heterozygous genotype in \gene{AKR1D1}, phased in the trio, belongs
to the \GII\ proband in whom the case-level reanalysis later made this diagnosis (Section~\ref{sec:review}).

\section{Discussion}\label{sec:discussion}

We have proposed an inferential procedure for gene-level burden analyses of rare-disease cohorts compared with
external controls, built on a hurdle model for gene-level scores of hypomorphic variation. The model describes
probands, parents and controls jointly, with a common gene field and group deviations of its own for carrier
status and for the score among carriers. The procedure combines permutation-calibrated candidate lists, labels from
sensitivity analyses, and a two-level rule that requires evidence within the cohort and is calibrated by redrawing
the transmissions in the families. We have applied it to paediatric cholestasis. Four findings bear on the use of
such procedures beyond this application.

First, and most important for practice, external controls are exposed to differences that no technical safeguard
removes and no label permutation calibrates. We harmonised variant calling, used a synonymous negative control,
repeated the analysis on callable positions and labelled call-set dependent candidates. The call-set
label and the mask exposed one artefact, \gene{ASAH1}, the synonymous control removed none, and the carrier-part
lists of the case--control contrasts still exceeded their label-permutation null. That null is, moreover, optimistic even as a
calibration against chance: a permutation removes the real differences between the groups, so the permuted fits
estimate a narrower spread of the control deviations than the real fit (in both sets the real value lay above the
95th percentile of the permutations; Section~\ref{sec:fit}) and shrink every gene more; in the simulation, the same effect placed the
estimated false discovery rate below the realised one (Section~\ref{sec:sim_results}). Yet the probands and the
unaffected parents had a comparable excess over the controls of variants absent from gnomAD, which is partly a
property of the score, since the public controls contributed to gnomAD, and the within-cohort contrasts were at the
level of their permutation null. Designs
with parents provide both the diagnostic (the comparison of parents with controls) and the remedy (evidence within
the cohort), at no extra sequencing cost when the parents are sequenced for diagnosis. The diagnostic is best made without the model. The model's contrasts of probands and of parents with the same
controls share the deviation of the controls, and the deviations of the parents are strongly shrunk, so the two
contrasts agree under permutation as well and their agreement says nothing about the data. The remedy needs its own
calibration: the probands who carry the transmitted alleles also drive the selection at level 1, so a transmission
test applied to the selected genes is anti-conservative. Redrawing the transmissions and refitting the model
removes this dependence at a cost of a few hundred fits. In our data the two-level rule reduced five case--control
candidates to one gene, \gene{ATP7B}, supported by transmissions in families, with 0.33 genes expected at level 2
under that null and a transmission $p$-value of 0.010 conditional on the selection.

Second, the simulation gives no evidence that the model adds power to the test of a single contrast. A Fisher test of carrier
status discriminated the spiked genes as well as the model for $m\ge 4$; for $m=2$ it was better in the de novo arms, whereas in the other arms
neither was consistently better. At the same level-1 list size, a two-level rule built from standard tests had similar sensitivity; the
model was more sensitive to inherited signals, the Fisher test to de novo signals, and the model's route through
probands above parents was less specific for signals shared by the whole cohort. One simulation arm placed the signal in the
score among carriers and left the carrier frequency unchanged. A test of carrier status cannot detect such a signal. The Gamma
part detected 35 to 68\% of the spiked genes, but its candidate lists remained at the level of their null. The rank-sum test of
the score was not applied to that arm, so the advantage of the model for genes such as \gene{ATP7B} is established
against tests of carrier status only. On the real data the difference lay
elsewhere. The standard rule selected the positive control \gene{ABCB4} and two other genes, all through the
comparison of probands with parents, in lists that its own null reproduced in full, whereas the model selected one
gene through the families, with a calibrated rate of one third. What the model adds instead is a joint
description of all groups, a separation of carrier frequency from the effect of the variants carried, and posterior
probabilities on a common scale for every contrast and part, on which the calibrated two-level rule is built.

Third, the two parts of the hurdle carry different information and should not be tied together. Copying the group
deviations from one part to the other gave positive copy coefficients close to one but a poorly calibrated
selection, and the independent deviations fitted better and were better calibrated. In the six main arms of the
simulation, whose spikes mostly turn non-carriers into carriers, almost all the detectable signal was in the
Bernoulli part; when the signal was placed in the score among carriers, the Gamma part detected it, but Gamma-part
candidate lists were at the level of their permutation null in every configuration. In a cohort of this size, the Gamma part is informative mainly through
genes with carriers in every group, where the predicted effect of the variants, not their presence,
distinguishes the probands. \gene{ATP7B} is such a gene: its carriers are only moderately more frequent in the
probands than in the controls (4 of 25 \GI\ probands against 9 of 103 controls), so a test of carrier status does
not select it, and the model does so through the Gamma part.

Fourth, the contribution of the network should be estimated rather than assumed, and estimated part by part. A
purely structured field fitted worse than an independent one, within one standard error in the carrier part and by
about two standard errors in the score among carriers. The BYM2 field, which estimates the structured share, had the
lowest WAIC in both sets, with about a sixth of the variance of the carrier-part field and almost none of
the score-part field structured on the network; its improvement over the independent field was about one
standard error and of the size of the variation between runs. Our criterion for a network claim, a WAIC improvement of two standard errors and a mixing parameter
above one half, was not met. The candidates of the primary model reach 0.90 with an independent field as well; the ICAR form added six level-1
genes, \gene{JUP} in the Bernoulli part and five in the Gamma part, none with family support. The network is
therefore a modelling device with a small contribution to the carrier part. It is also the instrument of panel
construction: one level-1 gene of the primary model, \gene{MED24}, and four of the six genes added by the ICAR form
entered the analysis through the network expansion. It is not evidence that disease genes cluster in the network,
which the clustering statistics do not support either.

The application yields one candidate for clinical follow-up, \gene{ATP7B}, with a case--control
probability between 0.83 and 0.95 across the sensitivity analyses, and at the threshold when the genes of the
clinical reports were left out of the probands' data, rather than an established association with
the disease of the cohort. The
clinical review (Section~\ref{sec:review}) favours population background or a modifying role for it, an
outcome that the calibration of the rule, with 0.33 genes expected at the second level under the null, had made
plausible from the start: the calibrated rate conveyed the uncertainty of the single selected gene. Which
genes reach level 1 depends on the Gamma part near the threshold, where the candidate lists are at the level of their
null: with the ICAR field in both parts, \gene{ATP7B} reached level 2 in every primary contrast and \gene{PIEZO1}
joined it, through a difference in ancestry. The simulation shows that the rule removes most cohort-level signals and keeps inherited and de novo ones,
but that its de novo route admits technical artefacts, so that de novo events in candidate genes should be confirmed independently; in the application, the two genes supported through this route were both explained by technical
events.

\subsection{Limitations}\label{sec:limitations}

\paragraph{External controls} Calling the variants of the public controls with the protocol of the cases
removes differences in variant calling, but not those in sequencing technology: the cases are exomes,
the controls whole genomes, and capture efficiency varies along the target. The negative control
corrects differences that act equally on hypomorphic and synonymous variants within a gene; it rests on
the assumption that detection depends on the gene and the individual but not on the functional class
of the variant, which fails where rare and common variants are detected with different sensitivity. In the
application the synonymous contrasts of the case-excess Bernoulli candidates were null ($P^S_g$ between 0.50 and
0.60) and none was selected on $\delta_g$, so the calibration neither confirmed nor removed any of them;
\gene{ASAH1}, the only one retained by the selection rule, was in tier 2.

\paragraph{Sample size and families} The groups are small, and the variance components of the smaller groups are
weakly identified: the deviations of \GII\ and \GIII\ are shrunk almost to zero, so their contrasts with \GI\ are
driven by the \GI\ deviations and the prior controls the amount of shrinkage. For the same reason, route (a) of the
two-level rule, probands above parents, is its least specific route. With 20 families and 21 affected
children, the transmission test has little power for single genes, and the second level can confirm a candidate
but rarely refute it.

\paragraph{Sequencing runs} Parents were sequenced mostly in the 2025 run and probands mostly in 2023, so the
contrasts between parents and probands are partly confounded with the run at the gene level. The run terms absorb
the average and gene-specific run differences estimated from the individuals of both groups in each run, but a
residual confounding cannot be excluded.

\paragraph{Network} The network reflects the current state of curated disease genes and of protein
interaction databases, which are biased towards well-studied genes, and its edges are unweighted.

\paragraph{Scores} The variant weights are heuristic summaries of predicted effects, zygosity is ignored and only
single-nucleotide variants are scored, so that a second allele of a recessive gene can be missed, as possibly for
\gene{ATP7B}. AlphaMissense predicts pathogenicity, not the direction of the effect, so that a missense variant that
increases or alters function, such as the gain-of-function variants of \gene{PIEZO1}, is weighted as if it reduced
it. Since the missense rule of Table~\ref{tab:weights} precedes the splice rule, a missense variant in a splice region
takes its AlphaMissense weight even where SpliceAI predicts a larger effect on splicing: of the 1,824 qualifying
missense variants carried by the individuals of the application, 69 lie in a splice region and 20 have a SpliceAI
score above their weight, 17 of them a score of 0.2 or more. The independence of the posterior samples of the hypomorphic and negative-control models in
\eqref{eq:delta} is an approximation, since both are fitted to the same individuals; a joint model of the two
outcomes is a natural extension.

\paragraph{Use of the same data} The form of the common field and the two-level rule were defined on the data of
the application, which also provide the transmission-randomisation null. The application therefore illustrates the
method rather than testing it; the simulation is the main evidence on its operating characteristics. The gene-level
findings of the application are exploratory and require replication in a larger cohort.

\subsection{Extensions}\label{sec:extensions}

The Gamma part could model the score among carriers through the number and the effects of
the variants, and a third part could describe two-hit events in recessive genes once cohorts are large enough; the
two-hit events tabulated in this application already contained one of the diagnoses made after the analysis
(Sections~\ref{sec:network_results} and~\ref{sec:review}). The two-level rule could be replaced by a joint model of case--control, proband--parent
and transmission data, in which the parents enter both as a group and as transmitters. The panel-wide transmission
count could be refined to gene sets, such as pathways or network modules, by comparing the burden of each affected
child with the mean of its parents, as in the polygenic transmission disequilibrium test \citep{weiner2017ptdt}.

\begin{acks}[Acknowledgments]
We sincerely thank Maria Giuseppa Mastrangelo and Adriano Dalena for providing part of the computer equipment used to carry out this work.
The authors used Claude (Anthropic), a large language model, to check the spelling and grammar of this article and to assist in writing the code of the analyses. The authors reviewed and verified all code and corrections, and take full responsibility for the content of this article. This work was supported by the Italian Ministry of Health,
through the contribution given to the Institute for Maternal and Child Health IRCCS Burlo
Garofolo, Trieste, Italy.
\end{acks}

\section*{Data availability}
Individual-level sequencing data of the probands, the parents and the in-house controls cannot be made publicly
available, under the terms of the informed consent and of the European General Data Protection Regulation
(Regulation (EU) 2016/679); the consent of the cholestasis cohort covers the publication of results without
identifying information, not the public release of individual-level sequence data. The genomes of the 1000 Genomes Project controls \citep{genomes2015,byrskabishop2022} and the
resources used to build the scores and the network, gnomAD \citep{karczewski2020gnomad}, AlphaMissense
\citep{cheng2023alphamissense}, GTEx \citep{gtex2020} and STRING \citep{szklarczyk2023string}, are publicly
available.

\section*{Competing interests}
The authors declare no competing interests.

\section*{Code availability}
The code is available from the corresponding author on request.

\begin{supplement}
\stitle{Supplement to ``Gene-level burden of hypomorphic variation in rare-disease cohorts with external controls: a
Bayesian hurdle model with calibrated within-cohort evidence''}
\sdescription{Details of score construction, network construction, variant calling and
quality control, genetic identity and ancestry checks, computation, model checking and posterior summaries, the comparison with
standard tests, the transmission-randomisation null and the conditional test of \gene{ATP7B}, and the comparison with a
Tweedie likelihood. In this version the supplement follows the references.}
\end{supplement}

\bibliographystyle{spr-ims-nameyear}
\bibliography{references}

\clearpage
\setcounter{section}{0}
\setcounter{table}{0}
\setcounter{figure}{0}
\setcounter{equation}{0}
\renewcommand{\thesection}{S\arabic{section}}
\renewcommand{\thetable}{S\arabic{table}}
\renewcommand{\thefigure}{S\arabic{figure}}
\renewcommand{\theequation}{S\arabic{equation}}
\renewcommand{\theHsection}{S\arabic{section}}
\renewcommand{\theHtable}{S\arabic{table}}
\renewcommand{\theHfigure}{S\arabic{figure}}
\renewcommand{\theHequation}{S\arabic{equation}}
\begin{center}
{\large\bfseries Supplement to ``Gene-level burden of hypomorphic variation in rare-disease cohorts with external controls: a
Bayesian hurdle model with calibrated within-cohort evidence''}
\end{center}

\section{Variant weights and transcript rule}\label{supp:scores}

\paragraph{Weights} The rules of Table~1 of the main text are applied to each variant--transcript pair
in the order listed. The predicted loss-of-function class is that of LOFTEE \citep{karczewski2020gnomad}
as reported by VEP \citep{mclaren2016vep}; for a missense variant the weight is the AlphaMissense
pathogenicity score of the substitution in that transcript \citep{cheng2023alphamissense}; for a variant
in a splice donor, acceptor or region position without a loss-of-function class, the weight is the
largest of the four SpliceAI delta scores (acceptor gain, acceptor loss, donor gain, donor loss)
\citep{jaganathan2019spliceai}. Synonymous, intronic, untranslated-region and other consequences receive
weight zero.

\paragraph{Transcript rule} For each gene, the candidate transcripts are the protein-coding transcripts
that carry a coding-sequence position for at least one variant observed in the data, excluding those with
an incomplete coding sequence (VEP flags \texttt{cds\_start\_NF} or \texttt{cds\_end\_NF}). If no complete
candidate is expressed at 0.1 TPM or more in liver, all protein-coding candidates are kept. Among the
candidates, the liver-expressed transcripts are retained by the relative rule of the main text, with GTEx
median transcript expression \citep{gtex2020}. The weight of a variant in a gene is the maximum weight
over the retained transcripts. A variant counts as synonymous in a gene if it is synonymous in at least
one retained transcript and has weight zero in all of them.

\paragraph{Variant identifiers} Variant identifiers of the per-individual variant lists and of the VEP
output are harmonised before joining: for VEP, alleles of different length are trimmed of the shared
first base and the position is shifted accordingly. Without this step, multiallelic sites and
insertions and deletions fail to join silently. Only biallelic single-nucleotide variants enter the
scores. The scoring code reproduces exactly, for every individual with a single call set, the scores of
the original pipeline restricted to biallelic single-nucleotide variants.

\section{Network construction}\label{supp:network}

\paragraph{Seeds} The seed set is the union of three sources, with no gene-by-gene selection:
(i) a list of 223 cholestasis genes derived from an earlier release of the Monarch Initiative knowledge graph; (ii) the genes
associated with the disease in the current Monarch knowledge graph \citep{putman2024monarch}, queried
with the MONDO identifier of progressive familial intrahepatic cholestasis (MONDO:0015762), which returned
the same genes as the broader terms ``cholestasis'' (MONDO:0001751) and ``familial intrahepatic
cholestasis'' (MONDO:0017290); (iii) 18 genes indicated by the clinical collaborators, 13 established
cholestasis genes and 5 candidates from their own studies. The union contains 236 genes. The current Monarch release
adds six genes to the earlier list (\gene{KIF12}, \gene{PSKH1}, \gene{SEMA7A}, \gene{SLC51A}, \gene{USP53} and
\gene{ZFYVE19}), four of which were also indicated by the clinical collaborators. Seeds enter the
network irrespective of hepatic expression, since their inclusion rests on disease association.

\paragraph{Interactors} The expansion was performed in the web interface of STRING version 12.0
\citep{szklarczyk2023string}, exported on 28 July 2026, since the programmatic expansion endpoints do not allow the evidence
channels to be restricted. The channels were neighbourhood, gene co-occurrence, co-expression,
experiments and curated databases; text mining and gene fusion were excluded. The expansion added the
first shell of interactors with a combined score of at least 0.15, up to the maximum of 500 interactors.
In the exported network, the text-mining and gene-fusion scores are zero for every association, including those
introduced by the expansion, and the combined score is that of the five retained channels. Every interactor has at
least three associations with the seeds on these channels. The STRING documentation does not state whether the
candidate interactors are also ranked on the active channels alone. The threshold of 0.15 is a retrieval parameter, satisfied by
every exported association, and was not reapplied.

\paragraph{Expression filter} The exported network had 734 genes: 234 seeds with at least one association
and 500 interactors. Interactors were retained if their most expressed transcript reaches 1 TPM in liver;
70 interactors without GTEx transcript data and 45 below the threshold were excluded, leaving 385. The
network therefore has 621 genes. The model graph is the unweighted graph of the exported associations
among them: 23,784 edges among 618 genes, with three genes without associations retained as isolated
nodes.

\paragraph{Analysis graphs} In each analysis set, genes without carriers of the analysed score are
removed from the data and from the graph; genes left without neighbours by this step remain as isolated
nodes. Table~\ref{tab:graphs} gives the graphs of the analysis sets. In every set, the genes with at least one
neighbour form a single connected component, so the number of components is one plus the number of isolated
genes. The sets with pooled probands have the same genes as those with separate proband groups.

\begin{table}
\caption{Graphs of the analysis sets: genes with at least one carrier of the analysed score, edges among them
and isolated genes. Mask: scores restricted to the callable mask; known: twin scores restricted to variants
present in gnomAD; phase 3: phase 3 exomes as controls.}\label{tab:graphs}
\begin{tabular}{@{}llrrr@{}}
\toprule
Set & Score & Genes & Edges & Isolated \\
\midrule
HF, PF & \texttt{h\_af05} & 498 & 16,814 & 2 \\
       & \texttt{h\_rare} & 469 & 14,979 & 2 \\
       & \texttt{h\_all}  & 524 & 18,380 & 2 \\
HF, PF, mask & \texttt{h\_af05} & 484 & 15,807 & 2 \\
       & \texttt{h\_rare} & 455 & 14,037 & 2 \\
       & \texttt{h\_all}  & 514 & 17,555 & 2 \\
HF, PF, known & \texttt{h\_af05} & 488 & 16,322 & 3 \\
HF, phase 3 & \texttt{h\_af05} & 515 & 17,797 & 2 \\
Strict \GI & \texttt{h\_af05} & 494 & 16,537 & 2 \\
Cardiology controls & \texttt{h\_af05} & 486 & 15,895 & 1 \\
\bottomrule
\end{tabular}
\end{table}

\section{Variant calling of the public controls}\label{supp:recalling}

\paragraph{Target intervals} All exons of the protein-coding transcripts of the 621 network genes in the
Ensembl release 113 annotation were padded by 100 base pairs on each side and merged, giving 7,760
intervals and 4.27 Mb; every network gene has at least one protein-coding exon.

\paragraph{Read retrieval} The 103 alignment files (CRAM, GRCh38 with decoy and HLA contigs) of the
high-coverage 1000 Genomes release \citep{byrskabishop2022} were read remotely, from a public mirror
byte-identical to the archive copy, with samtools, with up to five attempts per chromosome. A retrieval was accepted only if the command exited without error, its error stream
reported no failed or truncated read, and the output passed an integrity check. Reads were retrieved one chromosome at a time, since a dropped
connection can silently truncate a retrieval of all regions at once without failing the integrity check. Eleven individuals needed
more than one attempt for at least one chromosome, and all retrievals eventually succeeded.

\paragraph{Calling} Strelka2 germline version 2.9.10 \citep{kim2018strelka2} was run on each individual
separately, in exome mode and with the target intervals as call regions; the single-nucleotide variants that passed all filters of the caller were retained. The unfiltered output is kept for each individual.

\paragraph{Validation} For one individual, our genotypes on chromosomes 7, 17 and 22 were
compared with the public joint calls of the same release (GATK with variant quality score recalibration, variants that passed all filters, genotype-bearing files), restricted to the target intervals and to alternative
genotypes of that individual. A direct comparison of identifiers gave 311 shared variants. Among the
remaining records of the joint calls, 19 were multiallelic or encoded as multinucleotide records, and
after resolution to the allele carried by the individual they matched our variant and genotype
in every case. Further records of the joint calls were retained by the single-nucleotide filter since
one of their alternative alleles is a single-nucleotide variant, whereas the individual carries an
insertion, a deletion or a spanning deletion; these are not single-nucleotide variants of the individual
and were excluded. Four single-nucleotide variants of the joint calls were not in our call set: one
was called by Strelka2 but filtered for low genotype quality at depth 17, and three had no Strelka2
record. One of our variants was not in the joint calls. Relative to the joint calls, the sensitivity
was $330/334=98.8\%$ and the precision $330/331=99.7\%$, and all 330 shared variants had the same
genotype.

\paragraph{Quality control} Across the 103 individuals, the numbers of heterozygous and
homozygous-alternative PASS single-nucleotide calls had medians of about 2,360 and 1,470, and their ratio
had median 1.62 (interquartile range 1.54 to 1.69; range 1.26 to 1.94). The lowest ratio belongs to an
individual with an excess of homozygous calls on several chromosomes, a pattern consistent with long runs
of homozygosity rather than with a technical failure. Every individual had calls on all 23 chromosomes of
the target, and for every individual and autosome the share of retrieved reads was between 0.94 and 1.25
times the median share over individuals, which excludes truncated retrievals.

\paragraph{Haploid genotypes} Strelka2 reports a haploid genotype at a small number of positions where
the other allele lies within a called deletion. Since the scores count each distinct variant carried once,
irrespective of zygosity, a haploid alternative genotype counts as a carried variant, exactly as a heterozygous
or homozygous one; no haploid reference genotype occurs among the scored records. Haploid genotypes are rare and
equally frequent in the two series: 269 of the 257,336 single-nucleotide records of the in-house call sets on the padded
exons of the panel (0.10\%) and 461 of the 397,881 records of our control calls (0.12\%).

\section{Genetic identity and ancestry checks}\label{supp:identity}

Two statistics are used. For call sets with comparable sensitivity, PLINK \texttt{-{}-genome}
\citep{chang2015plink} is computed on linkage-pruned biallelic autosomal single-nucleotide variants whose
carrier frequency lies between 0.05 and 0.95 within every calling pipeline; a proportion of identity by
descent above 0.9 identifies the same individual, and parent--offspring pairs must have a proportion
between 0.4 and 0.6 with a probability of sharing no allele identical by descent below 0.1.

For call sets of lower sensitivity, PLINK estimates are distorted, since uncalled positions are read as
reference genotypes, and a rare-variant sharing statistic is used instead. Let $R_A$ be the set of
biallelic single-nucleotide variants of call set $A$ carried by two to four call sets of the cohort;
private variants are excluded since they are dominated by calling noise. For each pair, the sharing
rate $s_{AB}=|R_A\cap R_B|/(|R_A|\,|R_B|)$ is divided by its mean over pairs expected to be unrelated
within the same stratum of call set types, which gives an enrichment $e_{AB}$ that does not depend on the
sensitivity of the two call sets. Each call set of lower sensitivity is compared with all call sets of
another sequencing run, a comparison free of artefacts shared by samples processed together; its best
partner is the call set with the largest enrichment, accepted if this is at least twice the second
largest. A label is consistent if the best partner is the same individual or a first-degree relative
according to the study records.

In one sequencing run, the best-partner rule showed that from a given position of the run onwards each
call set belonged to the individual listed two positions later, with the last two call sets of the
displaced block belonging to the first two individuals of the block. Every call set of the run was
assigned to its genetic identity, and group and family membership follow that identity.

The checks were repeated on the final call sets. With KING-robust kinship on the sites captured in both runs
(Section~\ref{sec:qc}; carrier frequency between 0.10 and 0.90 in each run and differing by less than 0.15 between
them, 132,184 single-nucleotide variants), all 13 pairs of call sets of the same
individual had kinship coefficients between 0.39 and 0.43, and all 62 parent--offspring pairs of call sets between
0.150 and 0.203. These values are below the expected 0.5 and 0.25 but well separated from those of unrelated pairs,
which did not exceed 0.004. With KING-robust on common single-nucleotide variants, the 42 parent--offspring pairs of individuals had
coefficients between 0.239 and 0.264, and the parents of each family were unrelated. No label disagreed with the
corrected sample map.

\begin{figure}
\centering
\includegraphics[width=\textwidth]{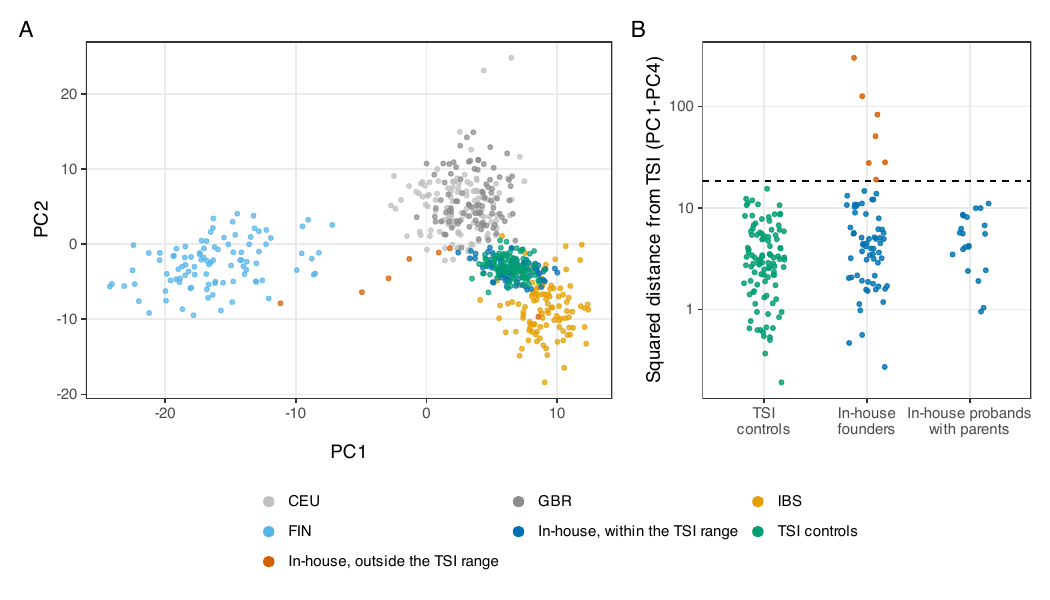}
\caption{Ancestry of the in-house individuals. (A) First two principal components fitted on the CEU, GBR, IBS and
FIN samples of the 1000 Genomes high-coverage panel; the TSI controls and the in-house individuals are projected.
(B) Squared Mahalanobis distance from the TSI controls on the first four components; dashed line, 0.999 quantile of
the $\chi^2_4$ distribution.}\label{fig:pca}
\end{figure}

\paragraph{Ancestry} Principal components were fitted on the 11,353 common autosomal variants of the
$F_{\mathrm{ST}}$ analysis in the CEU, GBR, IBS and FIN samples of the 1000 Genomes high-coverage panel, with the
genotypes standardised by the allele frequencies of these samples; the TSI controls of the phase 3 exome series and
the in-house individuals were projected onto the components (Figure~\ref{fig:pca}). Both sets are projected, so that
the shrinkage of projected scores towards the origin affects them alike. An individual lies outside the TSI range
if its squared Mahalanobis distance from the TSI controls on the first four components, with their mean and
covariance, exceeds the 0.999 quantile of the $\chi^2_4$ distribution, 18.5; the largest distance among the TSI
controls was 15.4. The in-house individuals lay with the TSI controls, except seven of the 68 founders: four \GI\ and
two \GII\ probands without sequenced parents, and one parent, with distances between 19.0 and 301. None of the 21
probands with sequenced parents exceeded the threshold. Six of the seven lay between the TSI controls and the CEU,
GBR and FIN samples, and one towards the IBS samples.

\section{Computation}\label{supp:computation}

\paragraph{Implementation} The hurdle model is fitted in R-INLA \citep{rue2009inla} as a model with two
likelihoods (binomial with one trial and Gamma) on a stacked response of length $2nG$: the first $nG$
entries hold $Z_{ig}$ and the second $nG$ entries hold $Y_{ig}$ when positive and are missing otherwise.
Every term of the linear predictor is duplicated with part-specific indices, so that each part has its
own intercept, fixed effects, individual effects, common gene field, group deviations and run terms. In the
primary model, the common gene field of both parts uses the \texttt{bym2} model with \texttt{scale.model = TRUE}
and \texttt{constr = TRUE}; the group deviations, the gene-level deviations of the 2025 run and the individual effects use the \texttt{iid}
model. All precisions have the penalised-complexity prior with $\pr(\sigma>1)=0.01$ \citep{simpson2017pc}, and the
BYM2 mixing parameter the penalised-complexity prior with $\pr(\varphi<0.5)=0.5$; the Gamma precision (the shape) has the default prior of R-INLA, a Gamma distribution with shape 1 and rate 0.01 on
the precision, and the fixed effects, intercepts included, have the default $\mathcal{N}(0,1000)$ prior.

\paragraph{Mode search} Each model is fitted three times: with the default settings; with tolerance
$10^{-4}$ and two restarts of the mode search from the default initial values; and with the same settings
from initial log precisions equal to zero. The fit with the largest log marginal likelihood is retained.

\paragraph{Posterior samples} From the retained fit, 1000 joint posterior samples are drawn with a fixed
seed. The samples provide the gene-level contrasts, the calibrated contrasts, the Moran statistics
and the posterior predictive checks. The expected log predictive density of the zero/non-zero outcome is
computed from the samples as $\sum_{i,g}\{\log \bar p_{ig} - V_{ig}\}$, where $\bar p_{ig}$ is the
posterior mean of the Bernoulli likelihood of $Z_{ig}$ and $V_{ig}$ the posterior variance of its
logarithm \citep{gelman2014waic}.

\paragraph{Permutations} Each permuted data set is fitted once, with the tighter tolerance and the
restarts, and with a seed determined by the permutation index; only the posterior probabilities of the
contrasts and the resulting selections are stored.

\paragraph{Environment} All fits were run on the ORFEO cluster of Area Science Park (Trieste) with R 4.5.3 and
R-INLA 26.8.7, with 8 threads per fit. A fit of the primary model to 192 individuals and 498 genes takes 8 to 22
minutes. The code is available from the corresponding
author on request.

\section{Model checks}\label{supp:checks}

\paragraph{Posterior predictive checks} For the primary model, the cells are the combinations of group and
sequencing run among the in-house groups, and \GIVa: seven cells in HF and five in PF. In each cell, the observed
proportion of zero scores and the observed mean of the positive scores lay inside the central 95\% interval of
their posterior predictive distributions (14 checks in HF and 10 in PF, none failed). Every retained fit of the
alternatives and of the sensitivity analyses passed the same checks (main text, Section~6.3).

\paragraph{Mode reached} The three runs of each primary fit agreed within 1.3 (HF) and 0.4 (PF) units of log
marginal likelihood. The retained run was the run with the tighter tolerance and restarts in HF and the default
run in PF.

\paragraph{Posterior summaries} Tables~\ref{tab:hyper} and \ref{tab:fixed} give the hyperparameters and the
fixed effects of the retained primary fits. The deviations of \GIVa\ have the largest standard deviation in the
Bernoulli part and, with those of \GI\ in HF, in the Gamma part; those of \GII, \GIII\ and \GXII\ are shrunk almost
to zero, with upper 95\% limits of 0.21 to 0.42. In the Bernoulli part, the probability of carrying a qualifying
variant increases with the coding-sequence length (0.62 per standard deviation of its logarithm, 95\% interval 0.54
to 0.70, in both sets) and with LOEUF (0.25, 0.17 to 0.33), that is, with the tolerance of the gene to
loss-of-function variation; the number of Hallmark sets has an interval that includes zero, and in the Gamma part none of
the gene covariates has an interval that excludes zero.
In the Bernoulli part, the 2025 run has a lower probability of carrying a qualifying variant, with a 95\% interval
of $\lambda^\B$ below zero in both sets, as expected from its lower sensitivity.

\begin{table}
\caption{Standard deviations $\sigma=\tau^{-1/2}$ of the Gaussian terms of the primary model: posterior median
and 95\% interval, obtained from those of the precisions. For the BYM2 common field, $\sigma$ refers to the whole
field and the mixing parameter $\varphi$, the share of its variance structured on the network, is given as posterior
mean and 95\% interval. Last row: Gamma shape $\kappa$.}\label{tab:hyper}
\begin{tabular}{@{}lllll@{}}
\toprule
 & \multicolumn{2}{c}{HF} & \multicolumn{2}{c}{PF} \\
Term & Bernoulli & Gamma & Bernoulli & Gamma \\
\midrule
Common gene field $u_g$ & 0.63 (0.56, 0.70) & 0.56 (0.51, 0.62) & 0.63 (0.57, 0.70) & 0.57 (0.51, 0.62) \\
Mixing parameter $\varphi$ of $u_g$ & 0.16 (0.06, 0.30) & 0.02 (0.001, 0.07) & 0.15 (0.06, 0.30) & 0.02 (0.001, 0.09) \\
Deviations, \GI\ & 0.13 (0.02, 0.40) & 0.22 (0.10, 0.37) & -- & -- \\
Deviations, \GII\ & 0.07 (0.02, 0.31) & 0.08 (0.02, 0.32) & -- & -- \\
Deviations, \GXII\ & -- & -- & 0.06 (0.01, 0.24) & 0.07 (0.01, 0.35) \\
Deviations, \GIII\ & 0.05 (0.01, 0.21) & 0.07 (0.02, 0.28) & 0.07 (0.02, 0.30) & 0.07 (0.01, 0.42) \\
Deviations, \GIVa\ & 0.32 (0.22, 0.44) & 0.22 (0.13, 0.34) & 0.32 (0.22, 0.44) & 0.21 (0.13, 0.32) \\
Run deviations $e_g$ & 0.18 (0.05, 0.39) & 0.09 (0.02, 0.29) & 0.19 (0.06, 0.44) & 0.09 (0.02, 0.47) \\
Individual effects $b_i$ & 0.03 (0.01, 0.10) & 0.05 (0.01, 0.11) & 0.04 (0.01, 0.17) & 0.05 (0.02, 0.11) \\
\addlinespace
Gamma shape $\kappa$ & & 1.65 (1.57, 1.73) & & 1.64 (1.56, 1.72) \\
\bottomrule
\end{tabular}
\end{table}

\begin{table}
\caption{Fixed effects of the primary model: posterior mean and 95\% interval. The gene covariates are
standardised; the group effects are relative to \GI\ (HF) or \GXII\ (PF).}\label{tab:fixed}
\begin{tabular}{@{}llll@{}}
\toprule
Set & Term & Bernoulli & Gamma \\
\midrule
HF & Intercept $\alpha$ & $-3.61$ ($-3.72$, $-3.50$) & $-1.28$ ($-1.39$, $-1.18$) \\
   & log coding length & 0.62 (0.54, 0.70) & $-0.02$ ($-0.09$, 0.05) \\   & Number of Hallmark sets & $-0.07$ ($-0.14$, 0.01) & 0.00 ($-0.06$, 0.06) \\
   & LOEUF & 0.25 (0.17, 0.33) & 0.00 ($-0.07$, 0.07) \\
   & \GII\ & 0.10 ($-0.04$, 0.24) & $-0.01$ ($-0.12$, 0.11) \\
   & \GIII\ & 0.12 ($-0.03$, 0.27) & 0.08 ($-0.05$, 0.22) \\
   & \GIVa\ & $-0.08$ ($-0.20$, 0.03) & 0.00 ($-0.11$, 0.10) \\
   & 2025 run $\lambda$ & $-0.17$ ($-0.30$, $-0.03$) & $-0.06$ ($-0.18$, 0.05) \\
\addlinespace
PF & Intercept $\alpha$ & $-3.55$ ($-3.64$, $-3.46$) & $-1.28$ ($-1.36$, $-1.20$) \\
   & log coding length & 0.62 (0.54, 0.70) & $-0.02$ ($-0.09$, 0.05) \\   & Number of Hallmark sets & $-0.07$ ($-0.14$, 0.01) & 0.00 ($-0.06$, 0.07) \\
   & LOEUF & 0.25 (0.17, 0.33) & 0.00 ($-0.06$, 0.07) \\
   & \GIII\ & 0.06 ($-0.07$, 0.19) & 0.08 ($-0.03$, 0.19) \\
   & \GIVa\ & $-0.14$ ($-0.23$, $-0.04$) & $-0.01$ ($-0.09$, 0.07) \\
   & 2025 run $\lambda$ & $-0.16$ ($-0.29$, $-0.02$) & $-0.06$ ($-0.18$, 0.05) \\
\bottomrule
\end{tabular}
\end{table}

\section{Standard tests}\label{supp:standard}

\paragraph{Tests} For each gene of the analysis set, the probands of the contrast (\GI\ in HF, \GI\ and \GII\ in
PF; \GII\ for the contrast of \GIVa\ with \GII) are compared with \GIVa\ by a one-sided Fisher exact test of carrier
status (score above zero, probands more often carriers) and by a one-sided Wilcoxon rank-sum test of the score,
zeros included (normal approximation with ties). The $p$-values are adjusted over the genes of the set by the
Benjamini--Hochberg procedure. The same tests compare the parents with \GIVa.

\paragraph{Standard two-level rule} Level 1 is reached by the Fisher test of the probands against \GIVa, at one
of three thresholds: $q\le 0.10$, nominal $p<0.05$, or, in the simulation, the $L$ genes with the smallest
$p$-values, where $L$ is the number of level-1 genes of the model in the same data set (8.5 to 31.6 genes on
average with separate proband groups, 7.4 to 33.5 with pooled probands). Within-cohort support comes from a
one-sided Fisher test of carrier status of the same probands against the parents ($p<0.05$, the analogue of
route (a) of the model), from the transmission test of the main text (route (b)) or from a candidate de novo event
(route (c)). The mixed rules combine the level 1 of one method with the support of the other.

\paragraph{Simulation} Table~\ref{tab:sim_matched} gives the sensitivity of the four combinations at matched
level-1 size and of the standard rule at the two fixed thresholds. Without a threshold, the areas under the curve
of the model and of the Fisher test differed by at most 0.04 in every arm with $m\ge 4$. With $m=2$ the model was
lower in the de novo arms (0.78 and 0.87 against 0.92 with separate proband groups, 0.75 and 0.85 against 0.95 and
0.96 with pooled probands) and, with pooled probands, in the other arms as well (by 0.01 to 0.06). It was higher in the
recessive and cohort-level arms with separate groups (0.87 to 0.94 against 0.82 to 0.92). At their usual
thresholds, the number of genes without a spike selected per data set was 3.6 to 9.9 for the model ($P\ge 0.90$),
1.0 to 4.0 for the Fisher test at $q\le 0.10$, 14.3 to 14.9 at $p<0.05$, and 13.4 to 13.9 (HF) and 4.0 to 11.0 (PF)
for the rank-sum test at $q\le 0.10$. The two-level rules selected 0.6 to 2.9 genes without a spike per data set
(model), 0.9 to 2.0 (standard rule at $p<0.05$) and 0 to 1.0 (standard rule at $q\le 0.10$).

\begin{table}
\caption{Simulation: share of the spiked genes selected by two-level rules, by arm, effect $m$ and set. Matched:
level 1 of the model, or the $L$ genes with the smallest Fisher $p$-values, with the support of the model or of
the standard tests. Fixed: standard rule with level 1 at Fisher $p<0.05$ or $q\le 0.10$.}\label{tab:sim_matched}
\begin{tabular}{@{}l>{\raggedright\arraybackslash}p{1.7cm}r cccc cc@{}}
\toprule
 & & & \multicolumn{4}{c}{Matched level 1 (level 1 / support)} & \multicolumn{2}{c}{Fixed} \\
Set & Arm & $m$ & model/model & model/std & Fisher/model & Fisher/std & $p<0.05$ & $q\le 0.10$ \\
\midrule
HF & recessive & 4 & 0.65 & 0.65 & 0.50 & 0.50 & 0.60 & 0.15 \\
   &           & 6 & 0.90 & 0.90 & 0.88 & 0.88 & 0.90 & 0.80 \\
   & de novo   & 4 & 0.63 & 0.63 & 0.75 & 0.75 & 0.90 & 0.28 \\
   &           & 6 & 0.93 & 0.93 & 0.98 & 0.98 & 1.00 & 0.90 \\
   & cohort-level & 6 & 0.08 & 0.00 & 0.08 & 0.00 & 0.00 & 0.00 \\
   & cohort-level, high weight & 6 & 0.10 & 0.05 & 0.10 & 0.05 & 0.05 & 0.05 \\
   & technical & 6 & 0.95 & 0.95 & 0.90 & 0.90 & 0.93 & 0.68 \\
\addlinespace
PF & recessive & 4 & 0.68 & 0.63 & 0.65 & 0.60 & 0.70 & 0.50 \\
   &           & 6 & 1.00 & 0.90 & 1.00 & 0.90 & 0.90 & 0.90 \\
   & de novo   & 4 & 0.85 & 0.85 & 0.98 & 0.98 & 1.00 & 0.75 \\
   &           & 6 & 0.98 & 0.98 & 1.00 & 1.00 & 1.00 & 0.98 \\
   & cohort-level & 6 & 0.20 & 0.00 & 0.20 & 0.00 & 0.00 & 0.00 \\
   & cohort-level, high weight & 6 & 0.30 & 0.03 & 0.30 & 0.03 & 0.03 & 0.03 \\
   & technical & 6 & 1.00 & 1.00 & 0.98 & 0.98 & 1.00 & 0.90 \\
\bottomrule
\end{tabular}
\end{table}

\paragraph{Real data} Table~\ref{tab:std_real} lists the genes at level 2 of the standard rule. The Fisher test at
$q\le 0.10$ selected \gene{ASAH1} only, in HF and PF; the rank-sum test selected 14 genes in HF and 4 in PF.
Against the parents, the Fisher test selected no gene and the rank-sum test one. The Spearman correlation over
genes of $-\log_{10}p$ of the probands and of the parents against \GIVa\ was 0.19 (Fisher) and 0.11 (rank-sum) in
HF, and 0.42 and 0.33 in PF. Under the transmission-randomisation null of Section~\ref{supp:tnull}, the standard rule
with level 1 at $p<0.05$ had null means of 13.4 genes at level 1 and 2.11 at level 2 in HF (observed 15 and 2),
1.33 at level 2 against \GII\ (observed 1) and 1.22 in PF (observed 1); almost all the null level-2 genes passed
through the parents, and a gene passed through the family routes in at most 16 of the 100 replicates. With level 1
at $q\le 0.10$, no gene reached level 2 in the data, and at most 0.14 genes under the null.

\begin{table}
\caption{Genes at level 2 of the standard rule with level 1 at Fisher $p<0.05$: carriers among the probands, the
parents and \GIVa, one-sided Fisher $p$-values against \GIVa\ (level 1, with BH $q$) and against the parents
(support). None had family support.}\label{tab:std_real}
\begin{tabular}{@{}llccccc@{}}
\toprule
Contrast & Gene & Probands & Parents & \GIVa & $p$ (q), level 1 & $p$, parents \\
\midrule
HF, \GIVa\ against \GI & \gene{ABCB4} & 6/25 & 2/40 & 4/103 & 0.004 (0.64) & 0.031 \\
 & \gene{PLEKHA4} & 6/25 & 1/40 & 6/103 & 0.013 (0.95) & 0.011 \\
HF, \GIVa\ against \GII & \gene{PRSS1} & 4/24 & 0/40 & 1/103 & 0.004 (0.74) & 0.017 \\
PF, \GIVa\ against \GXII & \gene{PRSS1} & 7/49 & 0/40 & 1/103 & 0.002 (0.26) & 0.012 \\
\bottomrule
\end{tabular}
\end{table}

\section{Transmission-randomisation null}\label{supp:tnull}

\paragraph{Construction} In each replicate, for every parent with a sequenced affected child and every gene, the
transmitted and the untransmitted parental haplotypes are exchanged with probability 1/2, independently over
parents, children and genes. Phase is taken from the trio; where the parent and the child are both heterozygous and
the other parent is heterozygous too, the parental origin of the child's allele is assigned at random. The scores
of the affected children are recomputed from the redrawn genotypes with the weights of the observed variants.
Candidate de novo variants, sites with Mendelian inconsistencies, variants on the sex chromosomes, the probands
without sequenced parents, the parents and all other individuals are kept as observed. The primary model is
refitted to each replicate, and the full two-level rule, level 1 included, is reapplied with the transmissions of
the same replicate. Each replicate is fitted once, with the settings of the permutation fits.

\paragraph{Checks} With no exchange, the procedure reproduced the observed scores of the children (largest
absolute difference $2.2\times 10^{-16}$) and the observed transmitted, untransmitted and de novo counts in all 313
genes with informative transmissions. Over the replicates, the panel-wide counts had means 395.85 transmitted and
400.15 untransmitted, against 411 and 385 observed.

\paragraph{Results} Over the 100 HF replicates, the genes that reached level 2 were \gene{PIEZO1} (29 replicates),
\gene{PKHD1} (3) and \gene{ATP7B} (1); 68 replicates had no gene at level 2, 31 had one and one had two. Against
\GII, 2 replicates had one gene; in PF, 10 had one. With family support restricted to the affected children outside
the level-1 contrast, the null mean in HF was 0.33 and a gene passed through the family routes in 4 replicates.

\paragraph{Conditional test of \gene{ATP7B}} \gene{ATP7B} has eight informative transmissions in the 20 families:
three to \GI\ probands and five to \GII\ probands, each from a heterozygous parent to a child heterozygous for one
qualifying variant. All $2^8=256$ configurations of the eight transmissions were enumerated; in each, the genotypes
and scores of the children in the gene were rebuilt, the primary model was refitted, and level 1 of the contrast of
\GIVa\ with \GI\ was evaluated. Table~\ref{tab:atp7b} gives the configurations selected at level 1 by number of
transmissions $T$. The selection is strongly associated with $T$, as expected, since the transmitted alleles are
part of the probands' scores. The conditional $p$-value is the share of selected configurations with $T\ge 8$,
$1/103=0.010$. Since the configurations are equally likely under the null, the unconditional $p$-value is
$1/256=0.004$, which equals the one-sided binomial $p$-value of the main text.

\begin{table}
\caption{\gene{ATP7B}: configurations of the eight informative transmissions selected at level 1 of the contrast of
\GIVa\ with \GI, by number of transmissions $T$.}\label{tab:atp7b}
\begin{tabular}{@{}lccccccccc@{}}
\toprule
$T$ & 8 & 7 & 6 & 5 & 4 & 3 & 2 & 1 & 0 \\
\midrule
Configurations & 1 & 8 & 28 & 56 & 70 & 56 & 28 & 8 & 1 \\
Selected & 1 & 7 & 20 & 31 & 28 & 13 & 3 & 0 & 0 \\
\bottomrule
\end{tabular}
\end{table}

\section{Tweedie likelihood}\label{supp:tweedie}

The Tweedie (compound Poisson--Gamma) distribution is the usual single-likelihood alternative for semi-continuous
outcomes. In it, a single linear predictor determines both the probability of a zero and the mean of the positive
values, whereas the hurdle model gives each its own predictor. A Tweedie model with the predictor of one part of the
hurdle model, with the ICAR or the independent form of the common field, passed the posterior predictive checks, but
its WAIC exceeded that of the primary hurdle model by 2090 to 2127 (standard error about 105) in HF and PF, and by 816
to 839 (standard error about 66) on carrier status alone. Its repeated runs differed by 8 to 30 units of log marginal
likelihood, against at most 1.3 for the hurdle model.

\end{document}